\pdfoutput=1
\documentclass[10pt,twocolumn,a4paper]{article}

\usepackage[a4paper,hmargin=20mm,vmargin=25mm,columnsep=0.25in]{geometry}
\usepackage[T1]{fontenc}
\usepackage[utf8]{inputenc}
\usepackage{lmodern}
\usepackage{microtype}

\usepackage[numbers,sort&compress]{natbib}

\usepackage{amsmath,amssymb,amsfonts}
\usepackage{graphicx}
\usepackage{algorithmic}
\usepackage{algorithm}
\usepackage{textcomp}
\usepackage{xcolor}
\usepackage{booktabs}
\usepackage{multirow}
\usepackage{pifont}
\usepackage{comment}
\usepackage{tikz}
\usetikzlibrary{shapes.geometric, arrows.meta, positioning, fit, backgrounds}
\usepackage{pgfplots}
\usepgfplotslibrary{fillbetween,groupplots}
\pgfplotsset{compat=1.18}
\usepackage{etoolbox}
\usepackage{adjustbox}
\usepackage[font=small,labelfont=bf]{caption}
\BeforeBeginEnvironment{tikzpicture}{\begin{adjustbox}{max width=\linewidth}}
\AfterEndEnvironment{tikzpicture}{\end{adjustbox}}

\definecolor{barblue}{RGB}{66,133,211}
\definecolor{ieegreen}{RGB}{0,128,102}
\definecolor{greenfill}{RGB}{180,230,210}
\definecolor{greyline}{RGB}{190,190,190}
\definecolor{o1green}{RGB}{0,150,115}
\definecolor{sigmaband}{RGB}{210,210,210}
\definecolor{clLH}{RGB}{31,119,180}
\definecolor{clRH}{RGB}{214,39,40}
\definecolor{clFT}{RGB}{44,160,44}
\definecolor{clTG}{RGB}{255,127,14}
\pgfplotsset{
  ieee/.style={
    font=\footnotesize,
    axis line style={draw=gray!60},
    tick style={draw=gray!60},
    grid=major, grid style={dotted,gray!35},
    major x tick style={draw=none},
    label style={font=\footnotesize},
    tick label style={font=\footnotesize},
    legend style={font=\footnotesize, draw=none, fill=none, inner sep=2pt},
  },
}

\usepackage[colorlinks=true,linkcolor=blue!50!black,citecolor=blue!50!black,
            urlcolor=blue!50!black,hyperfootnotes=false]{hyperref}
\hypersetup{
  pdftitle={FreqGen: Online Continual EEG Decoding with Frequency Guided Generative Replay},
  pdfauthor={Rahma Aroua, Leila Ben Othman, Zhongling Ji, Tiehang Duan},
  pdfkeywords={Brain-computer interface, EEG decoding, continual learning, online learning}
}

\title{\textbf{FreqGen: Online Continual EEG Decoding with\\
       Frequency Guided Generative Replay}}

\author{Rahma Aroua\textsuperscript{1}, Leila Ben Othman\textsuperscript{2}, Zhongling Ji\textsuperscript{3}, Tiehang Duan\textsuperscript{1}}
\date{}

\makeatletter
\newcommand\affilnote[1]{%
  \begingroup
  \renewcommand\thefootnote{}%
  \renewcommand\@makefntext[1]{\noindent##1}%
  \footnotetext{#1}%
  \endgroup}
\makeatother

\begin{document}

\maketitle
\affilnote{%
  \textsuperscript{1}Department of Computer Science, College of Computing,
  Grand Valley State University, Allendale, MI, United States\par
  \textsuperscript{2}LIPAH Research Laboratory, Faculty of Sciences of Tunis,
  University of Tunis El Manar, Tunis, Tunisia\par
  \textsuperscript{3}Department of Physics, College of Arts and Sciences,
  Syracuse University, Syracuse, NY, United States}

\begin{abstract}
Brain--computer interfaces based on motor-imagery EEG decoding require models to adapt continuously to new subjects without forgetting prior knowledge. Existing replay-based methods that store raw signal recordings raise data-retention concerns in clinical deployments and suffer from buffer dilution as the number of subjects grows. Generative-replay methods avoid storing raw samples but remain vulnerable to generator forgetting, i.e., the generative model itself forgets past subjects as new ones arrive. This paper introduces FreqGen, a framework for online continual EEG decoding that jointly addresses buffer dilution and generator forgetting. FreqGen encodes raw EEG trials into physiologically grounded band-covariance feature representations and synthesises replay data representative of past subjects using a class-conditional feature VAE, removing the need to store raw EEG recordings. A small buffer of real features complements the VAE. When no examples can be stored, self-replay limits the generator's forgetting of past subject distributions as the subject sequence grows. We evaluated FreqGen on the BCI-IV~2a and High-Gamma datasets under a subject-incremental Domain-IL scenario. With no examples stored, the generator alone reaches average accuracies of 50.82\% and 59.26\%, respectively, compared with at most 33.39\% and 48.40\% for EWC, LwF and ProNECL. When a buffer is allowed, at an equal number of stored feature vectors, FreqGen ranks first among the replay methods evaluated on both datasets.

\end{abstract}

\section{Introduction}
\label{sec:intro}

Motor imagery (MI) electroencephalography (EEG)-based brain--computer interfaces (BCIs) translate imagined movements into control signals for applications in assistive and rehabilitative devices and cognitive monitoring~\cite{lawhern2018eegnet}. Deployed BCIs operate in non-stationary settings: new users are enrolled over time, while memory or data-retention constraints preclude the indefinite storage of past recordings. The need to learn from subjects as they arrive without catastrophically forgetting earlier ones~\cite{kirkpatrick2017ewc} therefore defines a \emph{continual EEG decoding} problem~\cite{vandeven2019three}. Because the MI classes remain fixed while each subject has a distinct input distribution, this problem falls within the domain-incremental (Domain-IL) scenario of continual learning (CL)~\cite{vandeven2019three}; high inter-subject variability in EEG results in large shifts between consecutive domains.

This setting differs from classic \emph{cross-subject} decoding, where a model is trained once on a pooled collection of labelled recordings from multiple subjects~\cite{lotte2018review,wu2022transfer}. In continual decoding, subjects are processed \emph{sequentially}, with each arrival introducing a new domain. Only a bounded memory of earlier subjects is available, and the model must adapt to each new subject while retaining what it learned from previous ones. Although signals also drift across sessions of the same subject~\cite{gaur2021eeg}, the protocol used here pools each subject's sessions and therefore isolates the subject-to-subject shift.

Replay-based methods are widely used in Domain-IL continual learning~\cite{chaudhry2019er,delange2022survey}, but buffer-based replay presents two practical limitations in EEG applications. The first is \emph{buffer dilution}: as a fixed buffer is shared across an increasing number of past subjects, fewer trials can be retained per subject. Moreover, because raw EEG trials are large, a given memory budget can accommodate only a small number of them. Selective retrieval methods such as MIR~\cite{NIPS2019_9357} consequently have few trials from which to select, a limitation compounded by the low signal-to-noise ratio of EEG. The second limitation is \emph{data retention}: clinical BCI deployments may impose restrictions on how long raw recordings from past users can be retained. Two lines of work suggest a means of addressing both limitations. In continual image classification, mapping inputs to the \emph{frequency domain} with a wavelet transform and selecting class-relevant frequency components has been shown to improve both accuracy and training efficiency~\cite{liu2024clfd}. Generative replay, meanwhile, synthesizes pseudo-samples from a learned model, reducing or eliminating the need to store real samples from past tasks~\cite{shin2017dgr,vandeven2018genreplay,vandeven2020brain}. To the best of our knowledge, no prior work has combined these approaches for continual EEG decoding by performing generative replay in a frequency-band feature space.

We propose \textbf{FreqGen}, a framework for continual MI-EEG decoding that performs replay in a compact band-covariance feature space. FreqGen first maps raw EEG trials to band-covariance representations through a fixed \textit{Frequency-Aware Preprocessing Pipeline}, built on physiologically defined frequency bands. Because this representation does not change during training, it provides a stable and memory-efficient space in which  two continual learning mechanisms operate. \textit{Generative Feature Replay} uses a class-conditional feature VAE to synthesise, on demand, band-covariance features representative of previously encountered subjects. In the default configuration, this generator is combined with a bounded uniform replay buffer of real features. When retention of past examples is not permitted (the exemplar-free setting), the buffer is removed, and the generator, protected against forgetting by self-replay, provides all the replay material. Finally, in the default configuration only, \textit{Self-Distillation} from a frozen copy of the previous-stage model, used as a teacher, regularises the decision boundaries, limiting forgetting of previously encountered subjects as each new subject is incorporated.

\begin{figure*}[!t]
\centering
\includegraphics[width=\textwidth]{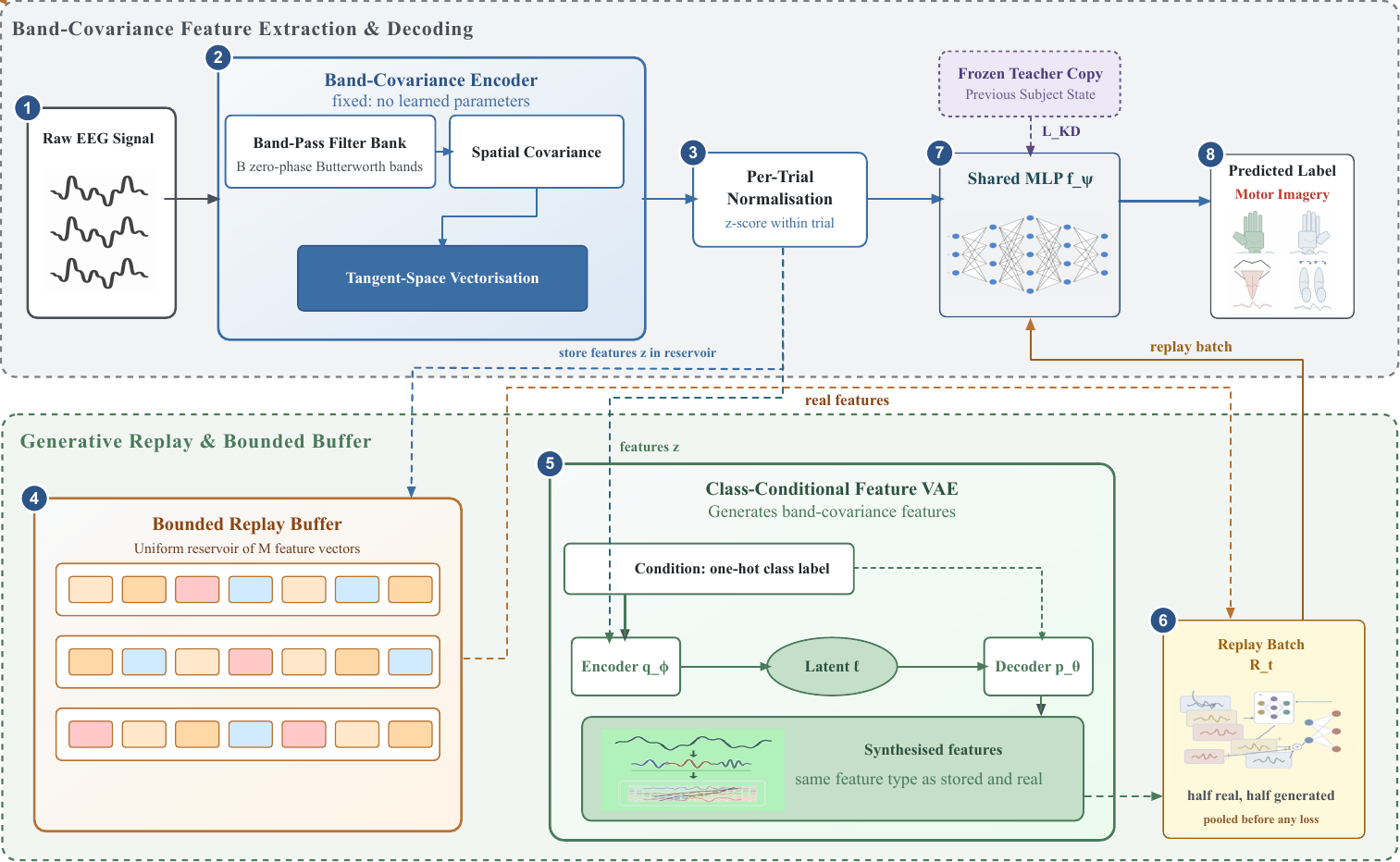}
\caption{Overview of FreqGen. \textbf{Feature extraction and decoding:} each raw EEG trial ($C$ channels, $L$ samples) is band-pass filtered into $B = 3$ bands, condensed into one regularised spatial covariance matrix per band, mapped to the tangent space, then vectorised and normalised within the trial to yield a feature $\mathbf{z}$ with dimension $d = B\,C(C+1)/2$; a shared MLP performs classification, and a frozen copy of the previous-subject classifier provides the distillation loss $\mathcal{L}_{\mathrm{KD}}$. \textbf{Generative replay and bounded buffer:} a class-conditional VAE together with a buffer of $M$ real features forms the replay batch $\mathcal{R}_t$ (half generated, half real) in the same feature space. Notation follows Section~\ref{sec:method}.}
\label{fig:overview}
\end{figure*}

We evaluate FreqGen on BCI-IV~2a~\cite{brunner2008bci} and the High-Gamma dataset~\cite{schirrmeister2017deep} using a sequential Domain-IL protocol. At an equal number of stored items, FreqGen achieves the highest Average Accuracy~(AA) and lowest Final Forgetting~(FF) among the bounded continual learning methods on both datasets: $\mathrm{AA} = 58.91\%$ and $\mathrm{FF} = 7.18\%$ on BCI-IV~2a, representing a 20.5\% reduction in FF relative to the strongest replay baseline~(ER~+~KD), and $\mathrm{AA} = 64.34\%$ and $\mathrm{FF} = 6.52\%$ on High-Gamma, representing a 21.4\% reduction relative to the strongest replay baseline~(DER++). 

FreqGen's clearest advantage emerges in the exemplar-free setting, where no past examples can be stored: generator-only replay reaches an average accuracy of $50.82\%$ on BCI-IV~2a and $59.26\%$ on High-Gamma, compared with at most $33.39\%$ and $48.40\%$ for our re-implementations of EWC, LwF and ProNECL
 (Table~\ref{tab:exemplar_free}). When a small buffer of real features is permitted, FreqGen ranks first on all metrics and both datasets at an equal number of stored items, although its margins over the strongest replay baselines remain within the variability observed across random seeds (Section~\ref{sec:experiments}); at equal memory in bytes, ER and DER++ are more accurate (Table~\ref{tab:bytematched}).

\medskip
\noindent The main contributions of this work are:
\begin{enumerate}
\item \textbf{Generative replay in a band-covariance feature
  space.}
  FreqGen trains a class-conditional feature VAE online to
  synthesise band-covariance representations of past subjects on
  demand, alongside a bounded uniform replay buffer of real feature
  vectors. Replaying in this space keeps memory costs low: a feature vector is approximately thirty times smaller than
  the trial it summarises on BCI-IV~2a and fifteen times smaller on High-Gamma. As a result, a given memory budget holds proportionally more replay items, the generator operates on compact inputs, and the buffer stores band-covariance vectors rather than raw EEG trials.

\item \textbf{Conditional generator protection.}
Instead of protecting the generator by default, as is common in generative replay, FreqGen adapts this protection to the replay setting: when a buffer of real features is available, the generator is left unprotected, which avoids the memory overhead of explicit protection without a loss of accuracy. When no past examples can be stored, it is protected through self-replay, which improves average accuracy by 12.66 percentage points on BCI-IV 2a and 3.96 on High-Gamma.

\item \textbf{Empirical evaluation under both item-level and byte-level memory accounting.} We evaluate FreqGen on the BCI-IV~2a and High-Gamma datasets under a
  sequential, subject-by-subject Domain-IL protocol, using Average
  Accuracy (AA), Backward Transfer (BWT) and Final Forgetting (FF), and compare it with existing continual learning methods under two complementary forms of memory accounting.
  The first follows the convention of matching the number of retained items, which obscures differences in the
  composition of an item across methods. 
  The second reports the complete persistent state of each method in bytes,
  including the model parameters, the replay buffer, the generator and the frozen teacher. At an equal number of stored items, FreqGen ranks ahead of ER, ER~+~KD
and DER++ on all three metrics and on both datasets, whereas at equal
persistent state ER and DER++ rank ahead of FreqGen (Table~\ref{tab:bytematched}). For a neural classifier, the generator is therefore justified when past examples cannot be kept, not as a way to save memory.
\end{enumerate}

\section{Related Work}
\label{sec:related}
\subsection{MI-EEG Classification}

Motor imagery EEG classification has been approached with classical signal processing and, more recently, with deep learning; transfer learning addresses the inter-subject variability that affects both.

\textbf{Classical signal processing approaches.} Early MI-BCI systems relied on hand-crafted spectral features of the event-related desynchronisation and synchronisation (ERD/ERS) of the mu and beta rhythms~\cite{939829}. Common Spatial Patterns~(CSP)~\cite{blankertz2008csp} became a standard feature extractor for two-class MI, computing spatial filters that maximise the variance of one class while minimising that of the other. Extensions include regularised CSP~\cite{lotte2010csp} and Filter Bank CSP~(FBCSP)~\cite{ang2008fbcsp}, which applies CSP within several frequency sub-bands. Riemannian approaches classify spatial covariance matrices directly, either on the manifold of symmetric positive-definite (SPD) matrices or after projecting them to a tangent space in which Euclidean classifiers apply~\cite{barachant2012riemannian}; the band-covariance representation used in this work follows the latter construction. Power spectral density features combined with linear discriminant analysis or support vector machines remain common reference baselines~\cite{lotte2018review}.

\textbf{Deep learning approaches.} Convolutional neural networks~(CNNs) are now widely used for end-to-end MI-EEG classification. EEGNet~\cite{lawhern2018eegnet} introduced a compact depthwise-separable architecture that generalises across EEG paradigms with very few parameters. ShallowConvNet and DeepConvNet~\cite{schirrmeister2017deep} showed that networks with temporal and spatial filtering stages can match FBCSP. EEG-Inception~\cite{zhang2021eeginception} uses multi-scale convolutions to capture temporal patterns at several resolutions, and EEG Conformer~\cite{song2023eegconformer} adds self-attention to a convolutional front end to model long-range temporal dependencies.

\textbf{Domain adaptation and transfer learning.} Inter-subject variability is a central challenge for MI-EEG decoding: models trained on one subject often perform poorly on another without recalibration~\cite{lotte2018review}. Transfer learning approaches either align source and target distributions or fine-tune a network trained on other subjects with a small calibration set from the target subject~\cite{wu2022transfer}. Alignment ranges from matching feature distributions in a learned space~\cite{wu2022transfer} to re-centring covariance matrices on the SPD manifold~\cite{zanini2018transfer,maman2019riemannian}. These approaches assume that source and target data are available together; they do not address the continual setting, in which past subjects cannot be retained for re-alignment.

\subsection{Continual Learning for EEG Decoding}

Continual learning (CL) trains a model on a sequence of tasks or data distributions without catastrophically forgetting what it learned earlier~\cite{mccloskey1989catastrophic,delange2022survey}. Three scenarios are commonly distinguished~\cite{vandeven2019three,vandeven2022three}: in \emph{Task-IL} the task identity is available at test time; in \emph{Domain-IL} the task stays the same while the input distribution shifts, and no identity is given at test time; and in \emph{Class-IL} new classes are added to the output space over time. Subject-incremental MI decoding is a Domain-IL problem (Section~\ref{sec:intro}): the four MI classes are shared by all subjects, and the subject is unknown at test time.

\textbf{Regularisation methods} penalise changes to parameters that were important for earlier tasks. EWC~\cite{kirkpatrick2017ewc} weights this penalty by a diagonal approximation of the Fisher information matrix, and Online EWC~\cite{schwarz2018progress} keeps a single running estimate instead of one per task. Regularisation works well when the task identity is known but falls behind replay when the input distribution shifts and no identity is given~\cite{vandeven2019three}. In our experiments, EWC stays close to sequential fine-tuning on both datasets (Table~\ref{tab:main_results}).

\textbf{Experience replay methods} revisit stored past samples. ER~\cite{chaudhry2019er} keeps a fixed-size buffer filled by reservoir sampling and is a strong baseline despite its simplicity~\cite{chaudhry2019er,vandeven2019three}. MIR~\cite{NIPS2019_9357} replays the stored samples whose loss would increase most under the current update. DER~\cite{buzzega2020der} stores the network's logits alongside each buffer sample and distils them, and DER++ adds a cross-entropy term on the stored labels. As published, these methods store raw input samples, which raises the data-retention issue noted in Section~\ref{sec:intro}, and a fixed buffer shared across subjects gives each subject fewer samples as the sequence grows.

\textbf{Generative replay methods} replace or supplement the buffer with a generative model that synthesises pseudo-samples of earlier tasks. Deep Generative Replay (DGR)~\cite{shin2017dgr} pairs a GAN with the task solver and trains the generator on a mixture of new data and its own samples, so that it continues to produce earlier tasks. Brain-Inspired Replay (BI-R)~\cite{vandeven2018genreplay,vandeven2020brain} moves replay from the input space to the network's internal representations. The generator can nevertheless forget earlier distributions as it is updated, which degrades the replayed samples~\cite{8851986}. \citet{harit2025ewcdiffusion} combine class-conditional diffusion replay with EWC for medical imaging, but apply EWC to the classifier rather than to the generator.

\textbf{Continual learning for EEG.} Most EEG-specific methods rely on stored samples. \citet{DUAN2024106338} maintain a balanced, informativeness-aware buffer for streaming EEG, \citet{duan2024retain} address online sequential EEG classification under subject shift, and \citet{li2024domain} combine memory replay with subject-invariant feature learning for domain-incremental MI classification. ProNECL~\cite{prototype_cl_eeg_2025} avoids stored samples by keeping class prototypes for cross-subject decoding. Generative replay has been applied to MI decoding only recently: \citet{yang2025gdtil} replay diffusion-generated temporal-spatial features in a task-incremental setting, in which new MI tasks rather than new subjects arrive. None of these works performs generative replay in a fixed band-covariance feature space for subject-incremental MI decoding, or examines when the generator needs protection from forgetting in that setting; FreqGen addresses both.

\subsection{Continual Learning in the Frequency Domain}

\citet{liu2024clfd} introduced Continual Learning in the Frequency Domain (CLFD), inspired by the varying sensitivity of the human visual system to different frequency components. CLFD maps each input image to the frequency domain with a wavelet transform and selects class-relevant frequency components for the classifier, improving both accuracy and training efficiency in continual image classification. Its design, however, targets natural images. In MI-EEG the relevant frequency structure is physiological: imagined movements modulate the mu (8--13~Hz) and beta (13--30~Hz) rhythms over the sensorimotor cortex~\cite{939829,pfurtscheller1999eeg}, and the signals are non-stationary, with high inter- and intra-subject variability~\cite{lotte2018review}. FreqGen therefore builds its frequency representation from band-pass filtering in physiologically motivated bands and spatial covariance within each band, rather than from an image transform.

Generative models have mainly been used in EEG for data augmentation within a fixed dataset. GANs have been used to synthesise additional training trials for BCI~\cite{fahimi2021gan} and for EEG-based emotion recognition~\cite{luo2020eeggan}. Generating raw EEG is difficult under the low signal-to-noise ratio, small trial counts and high inter-subject variability of typical BCI datasets; \citet{yang2025gdtil} generate temporal-spatial features rather than raw trials, partly because this is computationally cheaper. Integrating such a generator into a subject-incremental continual learning loop, in which the generator itself must retain earlier subjects, has received little attention.

\subsection{Current Research Gaps}
Two gaps motivate this work:
\begin{itemize}
  \item \textbf{Raw-data retention and buffer dilution.} Buffer-based replay methods~\cite{chaudhry2019er,buzzega2020der,caccia2022newinsightsreducingabrupt} store raw input samples. For EEG, this means retaining recordings of past users, a practice that clinical deployments may restrict. In addition, when a fixed-capacity buffer is shared across subjects, the number of samples kept for each subject decreases as the sequence grows, an effect we refer to as \emph{buffer dilution}. Given the low signal-to-noise ratio of EEG, a handful of stored trials may represent a subject poorly.
  \item \textbf{Generator forgetting.} Generative replay methods~\cite{shin2017dgr,vandeven2018genreplay,vandeven2020brain} limit generator forgetting by training each new generator on samples from the previous one, but errors in the replayed samples can accumulate as tasks are added~\cite{8851986}. To our knowledge, whether such protection is still needed when a buffer of real features complements the generator has not been tested directly.
\end{itemize}
\section{Method: FreqGen}
\label{sec:method}

\subsection{Overview}
FreqGen is a continual learning framework designed for motor imagery EEG decoding, which processes subjects sequentially without retaining raw recordings from previous users. As depicted in Fig.~\ref{fig:overview}, it comprises a fixed preprocessing pipeline and two continual learning mechanisms.

\textbf{Frequency-Aware Preprocessing Pipeline} (Section~\ref{sec:component1}). Each raw EEG trial undergoes band-pass filtering into three frequency bands, which are summarised by a regularised spatial covariance matrix for each band. These matrices are projected to the tangent space, vectorised, and normalised within the trial. The pipeline has no learned parameters and maintains no state between subjects. Its output defines the feature space shared by the classifier, the generator, and the replay buffer.

\textbf{Generative Feature Replay} (Section~\ref{sec:component2}) replays earlier subjects from two sources within this feature space: a class-conditional Feature VAE, which is updated with each subject's features and synthesises feature vectors on demand, and a bounded buffer of real feature vectors populated through reservoir sampling. Each update combines $32$ stored and $32$ generated vectors into a single replay batch. When storing past examples is not permitted, the buffer is removed, and the generator, protected by self-replay, supplies all replay.

\textbf{Self-Distillation} (Section~\ref{sec:component3}), used in the default configuration only, retains a frozen copy of the classifier at the end of training on each subject and employs it as a teacher on the replay batch while the next subject is learned, thereby constraining the extent to which decision boundaries established on earlier subjects can shift.

\subsection{Problem Statement of Continual EEG Decoding}
We address the challenge of continual learning in EEG-based motor imagery (MI) decoding, where a model must learn sequentially from individual subjects without retaining all previous data and without catastrophically forgetting earlier subjects. Let $\mathcal{X} = \mathbb{R}^{C \times L}$ represent the space of raw EEG trials with $C$ channels and $L$ time samples, and let $\mathcal{Y} = \{1,\dots,K\}$ denote the set of $K = 4$ movement classes; the specific classes for each dataset are detailed in Section~\ref{sec:experiments}. The learning sequence comprises $T$ subjects $S_1, \dots, S_T$. Each subject $S_t$ provides a dataset $D_t = \{(\mathbf{x}_i^{(t)}, y_i^{(t)})\}_{i=1}^{N_t}$, where $\mathbf{x}_i^{(t)} \in \mathcal{X}$ is an EEG trial, $y_i^{(t)} \in \mathcal{Y}$ is its class label, and $N_t$ is the number of training trials for subject $S_t$. Subjects are processed sequentially and are not revisited: once training progresses beyond $S_t$, its data are no longer accessible except through the bounded memory described below. Within a subject, the model may iterate multiple times over $D_t$.

\paragraph{Continual Domain-IL setting.} The problem is characterised as domain-incremental~\cite{vandeven2019three}: all subjects share the label space $\mathcal{Y}$, yet each subject defines a unique input distribution $P_t(\mathbf{x})$ due to the significant inter-subject variability of EEG. No subject identity is available during testing, so the model must predict the class from the EEG trial alone.

\paragraph{Constraints.} Two practical constraints influence the approach. First, \emph{data retention}: raw EEG recordings from previous subjects cannot be stored indefinitely. Second, \emph{memory}: the budget for information regarding past subjects is predetermined and shared across the entire sequence, so it cannot grow as subjects accumulate.

\paragraph{Objective.} At step $t$, the model has access only to the current dataset $D_t$ and the bounded memory. After learning from subjects $S_1, \dots, S_t$, it should maintain performance across all subjects, preserving accuracy on earlier subjects while adapting to the most recent one.

\subsection{Frequency-Aware Preprocessing Pipeline}
\label{sec:component1}

Before entering the continual learning loop, each raw EEG trial is converted into a fixed-length descriptor constructed from per-band spatial covariance. The construction has four steps: band-pass filtering into three frequency bands, estimation of a regularised spatial covariance matrix per band, projection of these matrices into a Euclidean tangent space in which a standard classifier and a standard density model can both operate, and per-trial normalisation. The resulting space is shared by the classifier, the generative replay mechanism, and the replay buffer described in Sections~\ref{sec:component2} and~\ref{sec:component3}. Because the dimension of the descriptor depends on the number of channels rather than on the trial length $L$, generative modelling remains tractable at the typical trial counts of EEG datasets.

\paragraph{Band-Pass Decomposition}
Given a trial $\mathbf{x} \in \mathbb{R}^{C \times L}$, we filter it into three bands $\mathcal{B}=\{\alpha,\beta,\gamma\}$ spanning 8--13~Hz, 13--30~Hz, and 30--40~Hz. The first two cover the mu (sensorimotor alpha) and beta rhythms that are modulated during motor imagery and execution~\cite{pfurtscheller1999eeg}; the third extends the representation to 40~Hz. Each band is obtained with a fourth-order Butterworth filter applied forward and backward, so that the response is zero-phase:

\begin{equation}
\mathbf{X}_b = \mathcal{R}\big(h_b * \mathcal{R}(h_b * \mathbf{x})\big) \in \mathbb{R}^{C \times L},
\qquad b \in \mathcal{B},
\label{eq:bandpass}
\end{equation}
where $h_b$ is the impulse response of the band-pass filter for band $b$, $*$ denotes filtering along the time axis of each channel, and $\mathcal{R}$ reverses the time axis. Filtering forward and then backward cancels the phase response of the filter and squares its magnitude response, so the output is zero-phase and the effective filter order is doubled. The same filter is applied to every channel; therefore, the relative timing of the channels is preserved within each band.

\paragraph{Regularised Spatial Covariance}
For each band we estimate the spatial covariance matrix across channels,
\begin{equation}
\begin{aligned}
\boldsymbol{\Sigma}_b ={}& \frac{1}{L}\,\mathbf{X}_b \mathbf{X}_b^{\!\top}
  + \varepsilon\,\frac{\mathrm{tr}\big(\frac{1}{L}\mathbf{X}_b \mathbf{X}_b^{\!\top}\big)}{C}\,\mathbf{I}\\
  &\in \mathbb{R}^{C \times C},
\qquad \varepsilon = 10^{-3},
\end{aligned}
\label{eq:cov}
\end{equation}
where the band-passed signal has approximately zero mean and the ridge term is proportional to the mean eigenvalue of the sample covariance, so it keeps the estimate positive definite and well conditioned without depending on the scale of the signal. The diagonal elements of $\boldsymbol{\Sigma}_b$ represent the band power of each channel, whereas the off-diagonal elements capture the co-variation between channel pairs within the band, information that would be lost in a channel-wise power summary. Such spatial patterns carry much of the discriminative information in motor imagery, which is why spatial covariance is fundamental to both CSP~\cite{blankertz2008csp} and Riemannian approaches~\cite{barachant2012riemannian} to MI decoding.

\paragraph{Tangent-Space Projection}
Covariance matrices are symmetric positive definite (SPD) and therefore reside on a curved manifold rather than in a vector space; treating them directly as vectors distorts the distances on which a classifier relies. We therefore map each matrix to the tangent space at the identity via the matrix logarithm and vectorise its upper triangular part, including the diagonal:
\begin{equation}
\begin{aligned}
\mathbf{z} = \Big[\,
  &\mathrm{vech}\big(\log \boldsymbol{\Sigma}_{\alpha}\big)^{\!\top},\;
   \mathrm{vech}\big(\log \boldsymbol{\Sigma}_{\beta}\big)^{\!\top},\\[-2pt]
  &\mathrm{vech}\big(\log \boldsymbol{\Sigma}_{\gamma}\big)^{\!\top}
  \Big]^{\!\top}
  \in \mathbb{R}^{3C(C+1)/2},
\end{aligned}
\label{eq:tangent}
\end{equation}
where $\log$ denotes the matrix logarithm and $\mathrm{vech}(\cdot)$ stacks the upper-triangular entries, with off-diagonal entries scaled by $\sqrt{2}$ so that the Euclidean norm of the vector equals the Frobenius norm of the matrix. This is the log-Euclidean mapping of SPD matrices~\cite{arsigny2007geometric}, which coincides with the tangent-space mapping used for EEG covariance descriptors when the identity is taken as the reference point~\cite{barachant2012riemannian}. For BCI-IV~2a ($C=22$), it gives $\mathbf{z}\in\mathbb{R}^{759}$, and for High-Gamma ($C=44$), $\mathbf{z}\in\mathbb{R}^{2{,}970}$. For brevity, we refer to $\mathbf{z}$ as a band-covariance feature in the remainder of this paper. The feature is classified directly by a multilayer perceptron $f_{\psi}$ shared across all subjects; no convolutional encoder is used.

\paragraph{Per-Trial Normalisation}
Inter-subject variability in EEG appears partly as systematic differences in scale: the same movement produces band power of different magnitude in different subjects. We remove this component trial by trial, standardising each descriptor with the mean and standard deviation of its own entries:
\begin{equation}
\tilde{z}_i = \frac{z_i - \mathrm{mean}(\mathbf{z})}
                   {\mathrm{std}(\mathbf{z}) + \epsilon},
\qquad i = 1,\dots,3C(C+1)/2,
\label{eq:trialz}
\end{equation}
with $\epsilon = 10^{-6}$. Because the statistics are computed within a single trial, this step requires no subject identity, no running estimates and no statistics carried across subjects. It is therefore compatible with the Domain-IL protocol, in which subject identity is unavailable at test time, and it adds nothing to the persistent state reported in Table~\ref{tab:main_results}.

 \subsection{Generative Feature Replay}
\label{sec:component2}
FreqGen replays previous subjects using two complementary sources, both operating within the band-covariance feature space described in Section~\ref{sec:component1}. The first source is a class-conditional Feature VAE, which generates feature vectors on demand. The second is a bounded buffer that anchors replay by storing a limited set of real feature vectors. In this section, $\mathbf{z} \in \mathbb{R}^{d}$, where $d = 3C(C+1)/2$, denotes a normalised band-covariance feature; the tilde from Eq.~(\ref{eq:trialz}) is omitted.

\paragraph{Class-Conditional Feature VAE}
FreqGen employs a class-conditional variational autoencoder (VAE)~\cite{kingma2013auto} to model the band-covariance features. Because it operates within a compact feature space rather than directly on raw EEG data, generation remains feasible despite the limited trial counts and low signal-to-noise ratio characteristic of EEG datasets. The VAE receives as input a feature vector $\mathbf{z}$ along with a conditioning vector $\mathbf{c} \in \mathbb{R}^{d_c}$. By default, $\mathbf{c}$ consists solely of the one-hot class label, so that $d_c = K = 4$ and the input dimension is independent of the number of subjects encountered. An alternative mode, which incorporates both class and subject information, preallocates a fixed maximum number of subjects instead of adding a coordinate for each new subject, thus maintaining a constant input dimension while limiting the stream length. However, a validation screen indicated no consistent advantage from subject conditioning; consequently, class-only conditioning is employed for all results presented herein. The encoder $q_\phi(\boldsymbol{\ell} \mid \mathbf{z}, \mathbf{c})$ maps the input to a Gaussian posterior over a latent code $\boldsymbol{\ell} \in \mathbb{R}^{d_z}$, while the decoder $p_\theta(\mathbf{z} \mid \boldsymbol{\ell}, \mathbf{c})$ reconstructs the feature vector from the sampled latent code and the condition. The VAE is trained by maximising the conditional evidence lower bound (ELBO):
\begin{equation}
\begin{aligned}
\mathcal{L}_{\mathrm{VAE}} =\;
  &\mathbb{E}_{q_\phi}\!\left[\log p_\theta(\mathbf{z}\mid\boldsymbol{\ell},\mathbf{c})\right]\\[-2pt]
  &- \beta_{\mathrm{KL}}\,\mathrm{KL}\!\left(q_\phi(\boldsymbol{\ell}\mid\mathbf{z},\mathbf{c})
    \;\|\; \mathcal{N}(\mathbf{0},\mathbf{I})\right),
\end{aligned}
\label{eq:vae}
\end{equation}
where $\beta_{\mathrm{KL}}$ weights the KL term. After training on each subject, the VAE is updated using that subject's features, starting from its previous weights. Under the default configuration, no additional measures are taken to prevent forgetting; in the exemplar-free configuration, the VAE is instead refitted on a combination of the new subject's features and samples drawn from its previous state. Section~\ref{sec:protection} analyses the circumstances under which this protection becomes necessary. During replay, latent codes are sampled from the prior $\boldsymbol{\ell} \sim \mathcal{N}(\mathbf{0}, \mathbf{I})$ and decoded with class labels drawn uniformly at random, producing synthetic feature vectors that enter the shared classifier at the same input as real and stored features; no separate classifier head is used.

\paragraph{Bounded Replay Buffer}
To complement generative replay with real features, we maintain a reservoir of fixed capacity $M$ that stores complete band-covariance feature vectors. Entries are inserted by standard reservoir sampling over the stream of all previous trials, ensuring that each trial encountered so far has an equal probability of being retained at any point in the sequence. The reservoir is shared among subjects and classes and is neither partitioned nor rebalanced. Its capacity is fixed in items; since each item is a feature vector rather than a trial, it requires fifteen to thirty times fewer bytes than a raw trial. Each entry comprises a feature vector $\mathbf{z}$ and its class label $y$; logits are not retained, so each item occupies $4d + 8$ bytes. During training on subject $t$, a replay batch is formed by drawing uniformly from the buffer and sampling the generator, with both sources combined into a single batch before any loss is computed (Section~\ref{sec:component3}). The stored entries are feature vectors and contain no raw EEG samples from previous subjects.

\subsection{Self-Distillation from the Previous Stage}
\label{sec:component3}

Replay supplies material from past subjects, but it does not by itself constrain how the decision function may move on that material. Self-distillation adds this constraint directly. At the end of training on subject $S_{t-1}$, the classifier is copied and frozen, giving a teacher $f_{\psi^{t-1}}$ whose outputs encode the decision boundaries reached so far.

During training on subject $S_t$, every replayed item, whether drawn from the buffer or synthesised by the VAE, is passed through both the teacher and the current classifier (the student), and the divergence between their output distributions is penalised:
\begin{equation}
\mathcal{L}_{\mathrm{KD}} =
  \tau^{2}\,\mathrm{KL}\!\left(
    \sigma\!\left(\frac{f_{\psi^{t-1}}(\mathbf{z})}{\tau}\right)
    \;\Big\|\;
    \sigma\!\left(\frac{f_{\psi^{t}}(\mathbf{z})}{\tau}\right)
  \right),
\label{eq:kd}
\end{equation}
where $\sigma$ denotes the softmax and $\tau$ the temperature. Real and generated features are pooled into a single replay batch $\mathcal{R}_t$ of $64$ examples, $32$ drawn from the buffer and $32$ sampled from the generator; one cross-entropy loss is computed over this batch, and the distillation term of Eq.~(\ref{eq:kd}) is applied to the same batch. The total objective on subject $S_t$ is
\begin{equation}
\mathcal{L} =
  \mathcal{L}_{\mathrm{CE}}^{\mathrm{new}} +
  \lambda_{\mathrm{replay}}\,
  \mathcal{L}_{\mathrm{CE}}\!\left(\mathcal{R}_t\right) +
  \lambda_{\mathrm{KD}}\,
  \mathcal{L}_{\mathrm{KD}}\!\left(\mathcal{R}_t\right),
\label{eq:total}
\end{equation}
where $\mathcal{L}_{\mathrm{CE}}^{\mathrm{new}}$ is the cross-entropy on the current subject's mini-batch, with $\lambda_{\mathrm{replay}} = \lambda_{\mathrm{KD}} = 1$ and $\tau = 2$ in every reported run. Pooling the two sources into one batch, rather than weighting a buffer loss and a generator loss separately, keeps the replay volume of FreqGen equal to that of ER and DER++ (Section~\ref{sec:experiments}). Distillation starts with the second subject, when a teacher first exists. The teacher is a second copy of the classifier and the only component of this mechanism that persists between subjects; with $228{,}740$ parameters on BCI-IV~2a, it accounts for $0.92$~MB of the persistent state reported in Table~\ref{tab:main_results}.

\subsection{Algorithmic Workflow}

Algorithm~\ref{alg:freqgen} summarises the FreqGen training procedure for a sequence of $T$ subjects in the default configuration.

\begin{algorithm}
\caption{FreqGen: sequential subject training (default configuration)}
\label{alg:freqgen}
\begin{algorithmic}[1]
\REQUIRE Subject sequence $\{D_1, \dots, D_T\}$, classifier $f_\psi$,
         VAE $(\phi, \theta)$, buffer $\mathcal{M}$
\FOR{$t = 1$ \TO $T$}
  \FOR{each epoch}
    \FOR{each mini-batch $(\mathbf{x}, y) \sim D_t$}
      \STATE Encode $\mathbf{z}$ by Eqs.~(\ref{eq:bandpass})--(\ref{eq:tangent})
             and normalise per trial (Eq.~\ref{eq:trialz})
      \STATE Compute $\mathcal{L}_{\mathrm{CE}}^{\mathrm{new}}$ on the current mini-batch
      \IF{$t > 1$}
        \STATE Draw $32$ real features from $\mathcal{M}$ and sample $32$
               synthetic features from the VAE
        \STATE Pool them into $\mathcal{R}_t$ and compute
               $\mathcal{L}_{\mathrm{CE}}(\mathcal{R}_t)$
        \STATE Compute $\mathcal{L}_{\mathrm{KD}}(\mathcal{R}_t)$ with the
               teacher $f_{\psi^{t-1}}$
      \ENDIF
      \STATE Update $f_\psi$ on the objective of Eq.~(\ref{eq:total})
    \ENDFOR
  \ENDFOR
  \STATE Insert subject $t$'s features into $\mathcal{M}$ by reservoir sampling
         over the stream of all trials seen so far (each trial offered once)
  \STATE Freeze a copy of the classifier as the teacher: $f_{\psi^{t}} \leftarrow f_\psi$
  \STATE Update the VAE on the features of subject $t$ with
         $\mathcal{L}_{\mathrm{VAE}}$ (Eq.~\ref{eq:vae}), starting from its previous weights
\ENDFOR
\end{algorithmic}
\end{algorithm}

\section{Experiments}
\label{sec:experiments}

\subsection{Datasets}

\paragraph{BCI-IV 2a Dataset.}
The BCI Competition IV Dataset~2a~\cite{brunner2008bci} is a widely used
benchmark for motor imagery EEG classification.
It comprises recordings from 9 healthy subjects performing four
imagined movements: left hand, right hand, feet, and tongue.
EEG was recorded at 250~Hz using 22 electrodes placed according to
the international 10--20 system, with a notch filter at 50~Hz and a
bandpass filter between 0.5 and 100~Hz applied during acquisition.
Each subject performed 576 labelled trials across two recording sessions (288 per session); we pool both sessions and hold out 20\% of each subject's trials as a test set, then a further 10\% of the remainder for validation, giving 414 training, 46 validation and 116 test trials per subject. Hyperparameters were selected on the validation split alone; the test split is reported and was never used for tuning.
Each trial spans 4 seconds following the cue onset, yielding
$C = 22$ channels and $L = 1001$ time steps at 250~Hz.
Subjects are processed sequentially in a fixed order~(S1 through S9)
under the Domain-IL protocol, with no subject identity available at
test time.

\paragraph{High-Gamma Dataset.}
The High-Gamma dataset~\cite{schirrmeister2017deep}, accessed via MOABB,
comprises recordings from 14 healthy subjects performing executed movements of the left hand, right hand and feet, together with a rest condition. It is a motor-execution rather than a motor-imagery benchmark; we include it as a second, larger motor decoding benchmark under the same protocol.
EEG was recorded at 500~Hz using 128 electrodes; we use the 44
task-relevant channels following the standard MOABB configuration.
Trials are extracted over the 4-second window following cue onset and
resampled to 250~Hz, giving $C = 44$ channels and $L = 1000$ time
steps, so that both datasets are processed at the same sampling rate.
A 4--40~Hz band-pass is applied before the per-band decomposition of
Section~\ref{sec:component1}.
The number of trials per subject ranges from 480 to 1073,
split into training, validation and test sets in the same proportions as BCI-IV 2a, approximately 72\%, 8\% and 20\% of each subject's trials.
This dataset serves as an independent evaluation benchmark to
assess the generalizability of FreqGen beyond BCI-IV~2a. Each
dataset is evaluated separately under the same sequential
Domain-IL protocol.

\subsection{Baselines}

FreqGen is benchmarked against eight established continual learning methods spanning regularization, prototype-based, buffer-based replay, and combined replay-distillation strategies. Fine-tuning and Joint training are additionally included as lower and upper performance bounds, respectively.
All baselines use the same MLP classifier and are trained under the
identical sequential Domain-IL protocol.
\begin{itemize}
\item \textbf{Joint training} pools all subjects' data and trains the model in a single pass, serving as an upper bound that is not achievable under the continual learning constraint.

\item \textbf{Fine tuning} sequentially updates the model on each new subject
without any mechanism to prevent forgetting, serving as lower bound
on performance.

\item \textbf{Elastic Weight Consolidation~(EWC)}~\cite{kirkpatrick2017ewc}
penalizes changes to parameters identified as important for past subjects
via the diagonal Fisher information matrix.

\item \textbf{ProNECL~(adapted)}~\cite{prototype_cl_eeg_2025}
maintains class prototypes updated by an exponential moving average. In the original method these prototypes act as training-time alignment targets for a learned DeepConvNet encoder, and a classifier head predicts the label. Our comparison replaces that encoder with the fixed band-covariance representation shared by every method here, so what we measure is the prototype mechanism on this substrate rather than the published method. The original work does not report a value for the moving-average coefficient; we selected it on validation data.

\item \textbf{Experience Replay~(ER)}~\cite{chaudhry2019er} maintains a
fixed-capacity replay buffer updated by reservoir sampling and
replays stored samples interleaved with current subject data.

\item \textbf{Maximally Interfered Retrieval~(MIR)}~\cite{NIPS2019_9357}
extends ER by selecting replay samples that would be most negatively
affected by the current gradient update, in place of uniform buffer sampling.

\item \textbf{Dark Experience Replay++~(DER++)}~\cite{buzzega2020der} augments
the replay buffer with stored output logits from past subjects, applying
knowledge distillation alongside cross-entropy replay to preserve soft
prediction distributions.

\item \textbf{ER-ACE}~\cite{caccia2022newinsightsreducingabrupt} modifies experience replay
with an asymmetric cross-entropy formulation that masks the
current-task loss to the classes present in the current task. We do not report it separately because it coincides with ER under our protocol: in Domain-IL, every subject contributes trials from all four motor
classes, so the mask always spans the full label set and the
asymmetric loss reduces exactly to standard ER at every step. Its benefit is specific to Class-IL
settings, where the label set grows over time.

\item \textbf{Learning without Forgetting~(LwF)}~\cite{b2ea90abe88b4eb983ba5315000e28db} distills
the previous-stage model on the current subject's data and retains no
past examples. It is included as a non-generative exemplar-free
reference.

\item \textbf{MUDVI (adapted)}~\cite{DUAN2024106338} maintains a balanced,
informativeness-aware buffer for streaming EEG. Our adaptation applies
its update at the end of each subject and therefore assumes known
subject boundaries; the update weight was selected by a sweep under
the same protocol as every other method.

\item \textbf{ER~+~KD}~\cite{chaudhry2019er,hinton2015distilling} adds the
frozen-teacher distillation of Section~\ref{sec:component3} to ER,
matching FreqGen in every component except the generator. It is
therefore the comparison that isolates the generator's contribution at
an equal number of stored items.

\end{itemize}
Changing the input representation does not change a continual learning
method: ER, MIR, DER++, EWC and LwF are defined by a buffer policy, a
loss and an update rule. What is held fixed is
the substrate on which they operate, so that the only difference
between methods is the mechanism itself.

We re-implemented MUDVI and ProNECL rather than reproducing them with the original code, and both required us to fix the settings that the papers leave unspecified. MUDVI updates its buffer at the end of each subject and therefore uses a known subject boundary, as FreqGen does when it freezes the teacher and refits the VAE. ProNECL was proposed for the same subject-incremental setting as this study and reports 77.18\% average accuracy on BCI-IV 2a with a learned DeepConvNet encoder whose embeddings are aligned to the prototypes. Our protocol fixes the representation and removes that encoder, so the 33.14\% obtained here measures the prototype mechanism on this substrate and should not be read as the performance of the published method. ProNECL's prototype EMA coefficient is unspecified in the original and was selected by a sweep under the same protocol as every other method.

All methods are re-implemented under the common protocol described
below, and the numbers reported here are not reproductions of the
published results, which used different inputs, backbones and training
budgets.

\subsection{Model Settings}

\paragraph{Classifier}
Because the tangent-space construction of Section~\ref{sec:component1} already
performs the spatial and spectral summarisation that a convolutional encoder would
learn, the descriptor is classified directly by a multilayer perceptron shared across
all methods, ensuring a fair comparison across the benchmark. The network has two hidden
layers, each followed by layer normalisation, a GELU nonlinearity and dropout 0.3,
mapping $\mathbb{R}^{d}\!\rightarrow\!\mathbb{R}^{256}\!\rightarrow\!\mathbb{R}^{128}
\!\rightarrow\!\mathbb{R}^{4}$.
For BCI-IV~2a ($d = 759$) this is 228{,}740 trainable parameters, 914{,}960 bytes at
single precision; for High-Gamma ($d = 2{,}970$) it is 794{,}756 parameters. No
convolutional backbone is used.

\paragraph{Feature construction}
Each trial is band-pass filtered into alpha~(8--13~Hz), beta~(13--30~Hz) and
gamma~(30--40~Hz) with fourth-order Butterworth filters applied forward and backward,
at a 250~Hz sampling rate on both datasets. A regularised
spatial covariance matrix is estimated per band, mapped through the matrix logarithm,
and its upper triangle vectorised; the three bands are concatenated, giving $d = 759$
for BCI-IV~2a and $d = 2{,}970$ for High-Gamma. Each descriptor is then standardised
using its own mean and standard deviation across its entries, with
$\epsilon = 10^{-6}$. Because these statistics are computed within a single trial,
normalization requires no subject identity, no running estimates and no state carried
between subjects.

\paragraph{Generative replay model}
The class-conditional Feature VAE takes as input a band-covariance
feature vector $\mathbf{z} \in \mathbb{R}^{d}$ and the one-hot class
label as conditioning vector. The encoder and decoder each consist of
two fully connected layers (256 and 128 units) with a latent space of
dimension 64. During replay, latent codes are sampled from
$\mathcal{N}(0, I)$ and decoded conditioned on the target class,
producing synthetic feature vectors that enter the shared classifier at the same input as real and stored features; 32 samples are drawn per update, with class labels sampled uniformly, so that
 the 64
replayed examples per update are split evenly between stored and
generated material. The reservoir holds 200 real band-covariance
feature vectors, the same item count as the buffer-based baselines.
The VAE is trained with the standard ELBO objective with KL weight
$\beta = 0.5$ and learning rate $10^{-3}$, for 100 epochs on each
arriving subject's features.

\paragraph{Optimization}
All methods use the Adam optimizer~\cite{kingma2014adam} with learning
rate $10^{-3}$ and train for 100 epochs per subject with batch size 64.
Replayed examples enter the loss with unit weight, and the
self-distillation term of Equation~(\ref{eq:kd}) uses weight
$\lambda_{\mathrm{KD}} = 1$ and temperature $\tau = 2$.
All experiments are run with five random seeds (42--46) and
results are reported as mean~$\pm$~standard deviation, except for the
order-sensitivity analysis, which uses three seeds (42--44) per ordering.

\subsection{Benchmarks and Evaluation Metrics}
\paragraph{Benchmark construction}
Each dataset is organised as a sequential stream of subjects $S_1, S_2, \dots, S_T$, presented one at a time. At step $t$, the model is updated with the current subject's training data $D_t$ and whatever memory of earlier subjects the method maintains. After training on $S_t$, the model is evaluated on the test sets of all subjects seen so far, $S_1, \dots, S_t$, with no subject identity provided. This yields a $T \times T$ accuracy matrix whose entry $a_{i,j}$ is the test accuracy on subject $S_j$ after the model has been trained through subjects $S_1, \dots, S_i$ ($i \ge j$).

\paragraph{Protocol controls}
All methods share the feature construction of Section~\ref{sec:component1}, the same MLP classifier, the same data splits, the same subject order, and the same budget of 100 epochs per subject. Results are reported as mean $\pm$ standard deviation over five seeds. The shared feature construction fits nothing: the tangent-space projection is taken at the identity rather than at an estimated mean, and the normalisation of Eq.~(\ref{eq:trialz}) uses only the trial being normalised. No statistic is estimated across trials, across subjects, or from a later stage of the sequence; therefore, the representation gives no method any information that it could not have had at that point in the stream.

Two quantities are held equal across replay-based methods rather than left to each method's own convention. First, the retained item count: ER, MIR, DER++, ER~+~KD, MUDVI, and FreqGen each retain 200 items. Because every method uses the same representation, an equal item count also means nearly equal stored bytes; the only differences are small per-item additions, such as the logits stored by DER++. Second, the replay volume: ER, ER~+~KD, DER++, and FreqGen replay 64 examples per update in their cross-entropy term, with FreqGen drawing 32 real and 32 generated. DER++ additionally retains its native logit-matching term, which we do not remove, and MIR retrieves the 32 most-interfered samples from a candidate pool of 50. Methods that retain no past example are reported separately in Table~\ref{tab:exemplar_free}.

\paragraph{Memory accounting}
In addition to the item count, we report the complete persistent state carried from one subject to the next in bytes: classifier weights, generator weights where present, stored items, frozen teacher where present, and any importance terms, such as a Fisher diagonal together with its parameter copy. Quantities recomputed within a subject do not count towards this total; in particular, the per-trial normalisation of Section~\ref{sec:component1} contributes nothing.

\paragraph{Metrics}
We report three standard continual learning metrics computed from the accuracy matrix:
\begin{itemize}
  \item \textbf{Average Accuracy (AA)}, the mean accuracy over all subjects after the final subject has been learned:
  \[
  \text{AA} = \frac{1}{T} \sum_{j=1}^{T} a_{T,j}.
  \]
  \item \textbf{Backward Transfer (BWT)}~\cite{LopezPaz2017GEM}, the average change in accuracy on each earlier subject between the moment it was learned and the end of the sequence; negative values indicate forgetting:
  \[
  \text{BWT} = \frac{1}{T-1} \sum_{j=1}^{T-1} \left(a_{T,j} - a_{j,j}\right).
  \]
  \item \textbf{Final Forgetting (FF)}, following~\cite{chaudhry2018riemannian}, the average gap between each earlier subject's peak accuracy and its final accuracy:
  \[
  \text{FF} = \frac{1}{T-1} \sum_{j=1}^{T-1} \max_{i \in \{j,\dots,T\}} \left(a_{i,j} - a_{T,j}\right).
  \]
\end{itemize}

\subsection{Experimental Results}

\paragraph{Comparison with Baseline Methods}
\begin{table*}[htbp]
  \centering
  \caption{Continual learning performance on BCI-IV~2a (9 subjects, 22 channels) and
  High-Gamma (14 subjects, 44 channels) under a sequential Domain-IL protocol.
  AA, BWT and FF are percentages (mean~$\pm$~std over five seeds);
  \emph{State} is the complete persistent learner state carried between subjects, in megabytes.
  $\uparrow$~=~higher is better; $\downarrow$~=~lower is better.
  \textbf{Bold}~=~best among the bounded continual learning methods.
  The upper bounds at the top of the table, and fine-tuning at the foot of
  the first block, are reference points and are excluded from ranking.
  All methods operate on the same feature representation, so no method
  in this comparison retains raw EEG trials.}
  \setlength{\tabcolsep}{4pt}
  \begin{adjustbox}{max width=\textwidth}
  \begin{tabular}{l cccc cccc}
    \toprule
    & \multicolumn{4}{c}{\textbf{BCI-IV~2a} (9 subjects)}
      & \multicolumn{4}{c}{\textbf{High-Gamma} (14 subjects)} \\
    \cmidrule(lr){2-5} \cmidrule(lr){6-9}
    Method
      & State (MB) & AA $\uparrow$ & BWT $\uparrow$ & FF $\downarrow$
      & State (MB) & AA $\uparrow$ & BWT $\uparrow$ & FF $\downarrow$ \\
    \midrule
    \multicolumn{9}{l}{\emph{Reference bounds }} \\
    Joint training (UB)
      & $0.932$
      & $63.31_{\scriptstyle\pm1.16}$
      & ---
      & ---
      & $3.196$
      & $70.25_{\scriptstyle\pm0.74}$
      & ---
      & --- \\
    ER, unbounded buffer (UB)
      & $12.274$
      & $63.01_{\scriptstyle\pm1.17}$
      & $-1.14_{\scriptstyle\pm1.35}$
      & $3.86_{\scriptstyle\pm0.92}$
      & $118.486$
      & $70.95_{\scriptstyle\pm1.08}$
      & $1.86_{\scriptstyle\pm1.43}$
      & $2.12_{\scriptstyle\pm0.96}$ \\
    Fine-tuning (LB)
      & $0.932$
      & $32.91_{\scriptstyle\pm1.09}$
      & $-38.47_{\scriptstyle\pm1.50}$
      & $38.47_{\scriptstyle\pm1.50}$
      & $3.196$
      & $47.30_{\scriptstyle\pm0.79}$
      & $-27.26_{\scriptstyle\pm1.03}$
      & $27.26_{\scriptstyle\pm1.03}$ \\
    \midrule
    \multicolumn{9}{l}{\emph{Bounded continual learning methods}} \\
    LwF~\cite{b2ea90abe88b4eb983ba5315000e28db}
      & $1.849$
      & $33.12_{\scriptstyle\pm0.35}$
      & $-24.40_{\scriptstyle\pm1.25}$
      & $25.39_{\scriptstyle\pm1.25}$
      & $6.377$
      & $47.40_{\scriptstyle\pm0.71}$
      & $-17.25_{\scriptstyle\pm1.13}$
      & $18.96_{\scriptstyle\pm0.86}$ \\
    ProNECL (adapted)~\cite{prototype_cl_eeg_2025}
      & $0.934$
      & $33.14_{\scriptstyle\pm0.51}$
      & $-36.85_{\scriptstyle\pm0.40}$
      & $36.85_{\scriptstyle\pm0.40}$
      & $3.198$
      & $48.40_{\scriptstyle\pm0.43}$
      & $-23.66_{\scriptstyle\pm0.51}$
      & $23.66_{\scriptstyle\pm0.51}$ \\
    EWC~\cite{kirkpatrick2017ewc}
      & $2.767$
      & $33.39_{\scriptstyle\pm0.61}$
      & $-38.34_{\scriptstyle\pm1.29}$
      & $38.34_{\scriptstyle\pm1.29}$
      & $9.559$
      & $47.72_{\scriptstyle\pm0.17}$
      & $-26.47_{\scriptstyle\pm0.65}$
      & $26.47_{\scriptstyle\pm0.65}$ \\
    MUDVI (adapted)~\cite{DUAN2024106338}
      & $1.544$
      & $45.27_{\scriptstyle\pm1.56}$
      & $-22.28_{\scriptstyle\pm2.86}$
      & $23.45_{\scriptstyle\pm2.39}$
      & $5.577$
      & $55.21_{\scriptstyle\pm0.77}$
      & $-16.47_{\scriptstyle\pm0.27}$
      & $17.69_{\scriptstyle\pm0.41}$ \\
    MIR~\cite{NIPS2019_9357}
      & $1.541$
      & $54.58_{\scriptstyle\pm2.25}$
      & $-10.52_{\scriptstyle\pm2.55}$
      & $10.99_{\scriptstyle\pm2.47}$
      & $5.574$
      & $58.94_{\scriptstyle\pm3.87}$
      & $-12.70_{\scriptstyle\pm3.73}$
      & $13.24_{\scriptstyle\pm3.82}$ \\
    DER++~\cite{buzzega2020der}
      & $1.545$
      & $56.30_{\scriptstyle\pm1.33}$
      & $-9.16_{\scriptstyle\pm1.73}$
      & $9.78_{\scriptstyle\pm1.65}$
      & $5.578$
      & $62.40_{\scriptstyle\pm2.61}$
      & $-7.23_{\scriptstyle\pm2.36}$
      & $8.29_{\scriptstyle\pm1.93}$ \\
    ER~\cite{chaudhry2019er}
      & $1.541$
      & $56.34_{\scriptstyle\pm1.13}$
      & $-8.43_{\scriptstyle\pm2.41}$
      & $9.18_{\scriptstyle\pm2.35}$
      & $5.574$
      & $61.09_{\scriptstyle\pm1.92}$
      & $-10.20_{\scriptstyle\pm2.09}$
      & $10.99_{\scriptstyle\pm1.72}$ \\
    ER + KD~\cite{chaudhry2019er,hinton2015distilling}
      & $2.459$
      & $57.41_{\scriptstyle\pm0.73}$
      & $-8.30_{\scriptstyle\pm2.08}$
      & $9.03_{\scriptstyle\pm1.47}$
      & $8.756$
      & $61.78_{\scriptstyle\pm1.43}$
      & $-8.13_{\scriptstyle\pm1.85}$
      & $9.32_{\scriptstyle\pm1.77}$ \\
    \textbf{FreqGen (ours)}
      & $\mathbf{4.399}$
      & $\mathbf{58.91_{\scriptstyle\pm2.15}}$
      & $\mathbf{-5.50_{\scriptstyle\pm2.98}}$
      & $\mathbf{7.18_{\scriptstyle\pm2.41}}$
      & $\mathbf{15.233}$
      & $\mathbf{64.34_{\scriptstyle\pm1.76}}$
      & $\mathbf{-4.03_{\scriptstyle\pm2.12}}$
      & $\mathbf{6.52_{\scriptstyle\pm1.74}}$ \\
    \bottomrule
  \end{tabular}
  \end{adjustbox}
  \label{tab:main_results}
\end{table*}
\begin{table*}[htbp]
  \centering
  \caption{FreqGen in its exemplar-free configuration, against
  fine-tuning, LwF, ProNECL and EWC, which also retain no past example.
  The generator carries all replay and is protected by self-replay;
  no real feature vector is stored at any point.
  Percentages, mean~$\pm$~std over five seeds.
  \emph{State} is the complete persistent state in megabytes, which for
  these methods is parameters only.
  $\uparrow$~=~higher is better; $\downarrow$~=~lower is better.
  Memory is near-matched against EWC: $2.872$ against $2.767$~MB on
  BCI-IV~2a and $9.673$ against $9.559$~MB on High-Gamma.}
  \setlength{\tabcolsep}{4pt}
  \begin{adjustbox}{max width=\textwidth}
  \begin{tabular}{l cccc cccc}
    \toprule
    & \multicolumn{4}{c}{\textbf{BCI-IV~2a} (9 subjects)}
      & \multicolumn{4}{c}{\textbf{High-Gamma} (14 subjects)} \\
    \cmidrule(lr){2-5} \cmidrule(lr){6-9}
    Method (no stored examples)
      & State (MB) & AA $\uparrow$ & BWT $\uparrow$ & FF $\downarrow$
      & State (MB) & AA $\uparrow$ & BWT $\uparrow$ & FF $\downarrow$ \\
    \midrule
    Sequential fine-tuning
      & $0.932$ & $32.91_{\scriptstyle\pm1.09}$ & $-38.47_{\scriptstyle\pm1.50}$ & $38.47_{\scriptstyle\pm1.50}$
      & $3.196$ & $47.30_{\scriptstyle\pm0.79}$ & $-27.26_{\scriptstyle\pm1.03}$ & $27.26_{\scriptstyle\pm1.03}$ \\
    LwF~\cite{b2ea90abe88b4eb983ba5315000e28db}
      & $1.849$ & $33.12_{\scriptstyle\pm0.35}$ & $-24.40_{\scriptstyle\pm1.25}$ & $25.39_{\scriptstyle\pm1.25}$
      & $6.377$ & $47.40_{\scriptstyle\pm0.71}$ & $-17.25_{\scriptstyle\pm1.13}$ & $18.96_{\scriptstyle\pm0.86}$ \\
    ProNECL (adapted)~\cite{prototype_cl_eeg_2025}
      & $0.934$ & $33.14_{\scriptstyle\pm0.51}$ & $-36.85_{\scriptstyle\pm0.40}$ & $36.85_{\scriptstyle\pm0.40}$
      & $3.198$ & $48.40_{\scriptstyle\pm0.43}$ & $-23.66_{\scriptstyle\pm0.51}$ & $23.66_{\scriptstyle\pm0.51}$ \\
    EWC~\cite{kirkpatrick2017ewc}
      & $2.767$ & $33.39_{\scriptstyle\pm0.61}$ & $-38.34_{\scriptstyle\pm1.29}$ & $38.34_{\scriptstyle\pm1.29}$
      & $9.559$ & $47.72_{\scriptstyle\pm0.17}$ & $-26.47_{\scriptstyle\pm0.65}$ & $26.47_{\scriptstyle\pm0.65}$ \\
    \midrule
    \textbf{FreqGen, generator only}
      & $\mathbf{2.872}$ & $\mathbf{50.82_{\scriptstyle\pm1.23}}$ & $\mathbf{-13.94_{\scriptstyle\pm2.12}}$ & $\mathbf{14.16_{\scriptstyle\pm1.90}}$
      & $\mathbf{9.673}$ & $\mathbf{59.26_{\scriptstyle\pm1.09}}$ & $\mathbf{-10.47_{\scriptstyle\pm1.25}}$ & $\mathbf{11.62_{\scriptstyle\pm1.44}}$ \\
    \bottomrule
  \end{tabular}
  \end{adjustbox}
  \label{tab:exemplar_free}
\end{table*}

Table~\ref{tab:main_results} reports continual learning performance on
both datasets, averaged over five seeds. Among the bounded continual
learning methods, FreqGen attains the highest Average Accuracy and the
lowest Final Forgetting on both benchmarks: $\mathrm{AA} = 58.91\%$ and
$\mathrm{FF} = 7.18\%$ on BCI-IV~2a, against $57.41\%$ and $9.03\%$ for
ER~+~KD, the strongest replay baseline on that dataset by both metrics;
and $\mathrm{AA} = 64.34\%$ and $\mathrm{FF} = 6.52\%$ on High-Gamma,
against $62.40\%$ and $8.29\%$ for DER++. The corresponding reductions
in Final Forgetting are $20.5\%$ and $21.4\%$. FreqGen ranks first on all three metrics on both datasets. The order behind it differs: ER + KD is second on BCI-IV 2a and DER++ on High-Gamma.

We report FreqGen's first place as a ranking, not as an established
separation. The margin over the strongest replay baseline is $1.50$
percentage points of average accuracy on BCI-IV~2a and $1.94$ on
High-Gamma, both smaller than FreqGen's own seed-to-seed standard
deviation on those datasets ($\pm2.15$ and $\pm1.76$). With five seeds
over nine and fourteen subjects, this design does not support a claim
of statistical separation at these margins.

\begin{table}
\caption{Comparison at equal persistent state. The buffers of ER and DER++ are
enlarged until their complete persistent state matches FreqGen's (4.399~MB on
BCI-IV 2a, 15.233~MB on High-Gamma). Percentages, mean $\pm$ std over five
seeds. $\uparrow$ = higher is better; $\downarrow$ = lower is better.}
\label{tab:bytematched}
\setlength{\tabcolsep}{3pt}
\begin{adjustbox}{max width=\columnwidth}
\begin{tabular}{@{}lrcrrr@{}}
\hline
Method & Items & State (MB) & AA $\uparrow$ & BWT $\uparrow$ & FF $\downarrow$ \\
\hline
\multicolumn{6}{@{}l}{\emph{BCI-IV 2a (9 subjects)}}\\
DER++   & 1131 &  4.393 & 62.38$_{\pm1.85}$ & $-$2.18$_{\pm2.03}$ & 4.33$_{\pm2.24}$ \\
ER      & 1138 &  4.396 & 60.63$_{\pm2.17}$ & $-$3.60$_{\pm2.42}$ & 6.08$_{\pm1.58}$ \\
FreqGen &  200 &  4.399 & 58.91$_{\pm2.15}$ & $-$5.50$_{\pm2.98}$ & 7.18$_{\pm2.41}$ \\
\hline
\multicolumn{6}{@{}l}{\emph{High-Gamma (14 subjects)}}\\
ER      & 1012 & 15.227 & 68.41$_{\pm0.33}$ & $-$1.25$_{\pm1.34}$ & 3.52$_{\pm1.00}$ \\
DER++   & 1011 & 15.231 & 67.89$_{\pm1.83}$ & $-$1.57$_{\pm1.50}$ & 3.96$_{\pm1.63}$ \\
FreqGen &  200 & 15.233 & 64.34$_{\pm1.76}$ & $-$4.03$_{\pm2.12}$ & 6.52$_{\pm1.74}$ \\
\hline
\end{tabular}
\end{adjustbox}
\end{table}
At an equal number
of retained items, the convention in the replay literature and the
basis of Table~\ref{tab:main_results}, FreqGen ranks first. At equal persistent state, ER and DER++ rank ahead, because the memory that FreqGen devotes to its generator and frozen teacher lets them store more real examples. FreqGen carries 4.399~MB on BCI-IV 2a and 15.233~MB on High-Gamma, of which the generator and the frozen teacher account for 2.858 and 9.659~MB. The same budget gives ER about 1{,}138 stored descriptors instead of 200 on BCI-IV 2a and 1{,}012 on High-Gamma. Table~\ref{tab:bytematched} reports that comparison: at matched bytes both ER and DER++ reach higher average accuracy and lower final forgetting than FreqGen on both datasets. For a neural classifier, the generator earns its place when past examples cannot be retained, not as a way to save memory; Table~\ref{tab:exemplar_free} and Section~\ref{sec:protection} report what it returns there.

Because every method in Table~\ref{tab:main_results} operates on the
same band-covariance representation, no method in this comparison
retains raw EEG trials. The absence of raw-trial storage is therefore a
property of the shared protocol rather than a distinguishing property
of FreqGen, and the comparison isolates the continual learning
mechanism rather than the input representation.

\paragraph{Per-Subject Accuracy Evolution}\label{sec:retention}

The $T \times T$ accuracy matrix $a_{i,j}$ gives a per-subject view of how
accuracy evolves. Each diagonal entry $a_{i,i}$ is the accuracy reached
immediately after training on subject $i$; the final row $a_{T,j}$ is the
accuracy retained on subject $j$ once the whole sequence has been seen. The
gap between the two measures per-subject forgetting.

Figure~\ref{fig:acc_matrix} shows the matrix on both datasets. On
BCI-IV~2a the largest gaps are on S2 and S1, which lose $11.7$ and $7.9$
percentage points between their own stage and the end of the sequence; S6
loses only $2.6$. On High-Gamma the largest gap is S1 at $13.5$ points,
followed by S4 and S6 at about $9.0$. Averaged over the first four subjects
the gap is $8.6$ points, against close to zero over the last four, so subjects
encountered early do carry most of the forgetting.

Two features of the matrix qualify that picture. A few subjects end higher
than they began, by $3.1$ points on S8 of BCI-IV~2a and $3.0$ on S13 of
High-Gamma, so later subjects can supply representations that help earlier
ones. And a low final accuracy is not always forgetting: S9 of High-Gamma
ends at $44.6\%$, but it reached only $45.8\%$ at its own stage, so it is a
subject the model never fitted well rather than one it lost. Entries above the diagonal, where the subject has not yet been seen, behave differently on the two datasets. They average 30.5\% on BCI-IV 2a, close to the 25\% chance level, but 40.4\% on High-Gamma. The High-Gamma figure is not spread evenly: S12 and S14 reach the high fifties and low sixties before they are seen, while S9, S11 and S13 stay at chance. Forward transfer on this benchmark is therefore confined to particular subjects rather than general, and the design does not control which ones.

\input{fig_acc_matrix}

\paragraph{Ablation Study}
To quantify what each component contributes, we remove components from the
full model and re-run the sequential Domain-IL protocol on both datasets. The
components ablated are the bounded replay buffer of real features, the
class-conditional Feature VAE and the self-distillation term; removing
the Feature VAE leaves replay from the buffer alone, which is exactly
ER~+~KD. Table~\ref{tab:ablation} reports the results, and the rows
below its midrule add the two generator-protection mechanisms that the
final design does not use. The analysis is organised at three levels:
averaged performance across all metrics, subject-level accuracy
patterns, and forgetting dynamics for the most consequential ablations.

\begin{table*}[htbp]
  \centering
  \caption{Component ablation on BCI-IV~2a and High-Gamma
  (percentages, mean~$\pm$~std over five seeds).
  Rows above the midrule remove one or more components of FreqGen; rows below add a generator-protection mechanism that the final design does not use. The two rows without the replay buffer also run without self-distillation, since no frozen teacher is retained once replay comes from the generator alone; their reported state carries no teacher accordingly.
  $\uparrow$~=~higher is better; $\downarrow$~=~lower is better.
  \textbf{Bold}~=~the full model.}
  \setlength{\tabcolsep}{4pt}
  \begin{adjustbox}{max width=\textwidth}
  \begin{tabular}{l cccc cccc}
    \toprule
    & \multicolumn{4}{c}{\textbf{BCI-IV~2a} (9 subjects)}
      & \multicolumn{4}{c}{\textbf{High-Gamma} (14 subjects)} \\
    \cmidrule(lr){2-5} \cmidrule(lr){6-9}
    Variant
      & State (MB) & AA $\uparrow$ & BWT $\uparrow$ & FF $\downarrow$
      & State (MB) & AA $\uparrow$ & BWT $\uparrow$ & FF $\downarrow$ \\
    \midrule
    \textbf{FreqGen (full)}
      & $\mathbf{4.399}$
      & $\mathbf{58.91_{\scriptstyle\pm2.15}}$
      & $\mathbf{-5.50_{\scriptstyle\pm2.98}}$
      & $\mathbf{7.18_{\scriptstyle\pm2.41}}$
      & $\mathbf{15.233}$
      & $\mathbf{64.34_{\scriptstyle\pm1.76}}$
      & $\mathbf{-4.03_{\scriptstyle\pm2.12}}$
      & $\mathbf{6.52_{\scriptstyle\pm1.74}}$ \\
    w/o Knowledge Distillation
      & $3.481$
      & $57.13_{\scriptstyle\pm2.00}$
      & $-8.32_{\scriptstyle\pm2.13}$
      & $9.46_{\scriptstyle\pm2.27}$
      & $12.051$
      & $63.95_{\scriptstyle\pm0.82}$
      & $-6.05_{\scriptstyle\pm0.61}$
      & $7.60_{\scriptstyle\pm0.61}$ \\
    w/o Feature VAE (= ER + KD)
      & $2.459$
      & $57.41_{\scriptstyle\pm0.73}$
      & $-8.30_{\scriptstyle\pm2.08}$
      & $9.03_{\scriptstyle\pm1.47}$
      & $8.756$
      & $61.78_{\scriptstyle\pm1.43}$
      & $-8.13_{\scriptstyle\pm1.85}$
      & $9.32_{\scriptstyle\pm1.77}$ \\
    w/o Feature VAE and KD (= ER)
      & $1.541$
      & $56.34_{\scriptstyle\pm1.13}$
      & $-8.43_{\scriptstyle\pm2.41}$
      & $9.18_{\scriptstyle\pm2.35}$
      & $5.574$
      & $61.09_{\scriptstyle\pm1.92}$
      & $-10.20_{\scriptstyle\pm2.09}$
      & $10.99_{\scriptstyle\pm1.72}$ \\
    w/o Replay buffer
      & $2.872$
      & $38.16_{\scriptstyle\pm0.82}$
      & $-29.91_{\scriptstyle\pm1.31}$
      & $30.54_{\scriptstyle\pm1.19}$
      & $9.673$
      & $55.30_{\scriptstyle\pm0.88}$
      & $-15.62_{\scriptstyle\pm0.85}$
      & $16.61_{\scriptstyle\pm1.04}$ \\
    w/o Replay buffer, + self-replay
      & $2.872$
      & $50.82_{\scriptstyle\pm1.23}$
      & $-13.94_{\scriptstyle\pm2.12}$
      & $14.16_{\scriptstyle\pm1.90}$
      & $9.673$
      & $59.26_{\scriptstyle\pm1.09}$
      & $-10.47_{\scriptstyle\pm1.25}$
      & $11.62_{\scriptstyle\pm1.44}$ \\
    w/o buffer and VAE (= fine-tuning)
      & $0.932$
      & $32.91_{\scriptstyle\pm1.09}$
      & $-38.47_{\scriptstyle\pm1.50}$
      & $38.47_{\scriptstyle\pm1.50}$
      & $3.196$
      & $47.30_{\scriptstyle\pm0.79}$
      & $-27.26_{\scriptstyle\pm1.03}$
      & $27.26_{\scriptstyle\pm1.03}$ \\
    \midrule
    + Fisher consolidation
      & $8.279$
      & $59.27_{\scriptstyle\pm1.80}$
      & $-5.52_{\scriptstyle\pm2.09}$
      & $6.92_{\scriptstyle\pm1.50}$
      & $28.187$
      & $64.23_{\scriptstyle\pm1.94}$
      & $-3.52_{\scriptstyle\pm2.73}$
      & $6.96_{\scriptstyle\pm2.06}$ \\
    + Self-replay protection
      & $4.399$
      & $56.74_{\scriptstyle\pm1.23}$
      & $-8.06_{\scriptstyle\pm1.55}$
      & $8.51_{\scriptstyle\pm1.39}$
      & $15.233$
      & $64.31_{\scriptstyle\pm1.06}$
      & $-4.56_{\scriptstyle\pm1.27}$
      & $5.90_{\scriptstyle\pm1.18}$ \\
    \bottomrule
  \end{tabular}
  \end{adjustbox}
  \label{tab:ablation}
\end{table*}

\begin{figure*}[t]
\centering

\begin{minipage}[t]{0.33\textwidth}
\centering
\begin{tikzpicture}
\begin{axis}[
  width=\linewidth, height=\linewidth,
  ybar=0pt, bar width=5pt,
  area legend,
  ymin=25, ymax=72,
  ytick={30,40,50,60,70},
  yticklabel={\pgfmathprintnumber{\tick}\%},
  ylabel={Accuracy},
  ylabel style={font=\scriptsize},
  xtick={1,2,3,4,5},
  xticklabels={
    {FreqGen (full)},
    {w/o Distillation},
    {w/o Feature VAE},
    {w/o Replay buffer},
    {w/o buffer \& VAE}
  },
  xticklabel style={font=\tiny, rotate=40, anchor=east},
  legend style={at={(0.5,-0.40)}, anchor=north, legend columns=2,
                font=\tiny, draw=none, fill=none},
  major x tick style={draw=none},
  ymajorgrids, grid style={dashed, gray!20}
]
  \addplot[fill=ieegreen, draw=ieegreen!60!black,
    error bars/.cd, y dir=both, y explicit,
    error bar style={black, line width=0.4pt}] coordinates {
    (1,58.91) +- (0,2.15) (2,57.13) +- (0,2.00) (3,57.41) +- (0,0.73)
    (4,38.16) +- (0,0.82) (5,32.91) +- (0,1.09)
  }; \addlegendentry{BCI-IV 2a}

  \addplot[fill=barblue, draw=barblue!60!black,
    error bars/.cd, y dir=both, y explicit,
    error bar style={black, line width=0.4pt}] coordinates {
    (1,64.34) +- (0,1.76) (2,63.95) +- (0,0.82) (3,61.78) +- (0,1.43)
    (4,55.30) +- (0,0.88) (5,47.30) +- (0,0.79)
  }; \addlegendentry{High-Gamma}
\end{axis}
\end{tikzpicture}\hfill
\par\vspace{2pt}\footnotesize\textbf{(a)} Average Accuracy (AA) $\uparrow$\par
\end{minipage}\hfill
\begin{minipage}[t]{0.33\textwidth}
\centering
\begin{tikzpicture}
\begin{axis}[
  width=\linewidth, height=\linewidth,
  ybar=0pt, bar width=5pt,
  area legend,
  ymin=-45, ymax=0,
  ytick={-40,-30,-20,-10,0},
  yticklabel={\pgfmathprintnumber{\tick}\%},
  ylabel={Transfer Rate},
  ylabel style={font=\scriptsize},
  xtick={1,2,3,4,5},
  xticklabels={
    {FreqGen (full)},
    {w/o Distillation},
    {w/o Feature VAE},
    {w/o Replay buffer},
    {w/o buffer \& VAE}
  },
  xticklabel style={font=\tiny, rotate=40, anchor=east},
  legend style={at={(0.5,-0.40)}, anchor=north, legend columns=2,
                font=\tiny, draw=none, fill=none},
  major x tick style={draw=none},
  ymajorgrids, grid style={dashed, gray!20}
]
  \addplot[fill=ieegreen, draw=ieegreen!60!black,
    error bars/.cd, y dir=both, y explicit,
    error bar style={black, line width=0.4pt}] coordinates {
    (1,-5.50) +- (0,2.98) (2,-8.32) +- (0,2.13) (3,-8.30) +- (0,2.08)
    (4,-29.91) +- (0,1.31) (5,-38.47) +- (0,1.50)
  }; \addlegendentry{BCI-IV 2a}

  \addplot[fill=barblue, draw=barblue!60!black,
    error bars/.cd, y dir=both, y explicit,
    error bar style={black, line width=0.4pt}] coordinates {
    (1,-4.03) +- (0,2.12) (2,-6.05) +- (0,0.61) (3,-8.13) +- (0,1.85)
    (4,-15.62) +- (0,0.85) (5,-27.26) +- (0,1.03)
  }; \addlegendentry{High-Gamma}
\end{axis}
\end{tikzpicture}\hfill
\par\vspace{2pt}\footnotesize\textbf{(b)} Backward Transfer (BWT) $\uparrow$\par
\end{minipage}\hfill
\begin{minipage}[t]{0.33\textwidth}
\centering
\begin{tikzpicture}
\begin{axis}[
  width=\linewidth, height=\linewidth,
  ybar=0pt, bar width=5pt,
  area legend,
  ymin=0, ymax=45,
  ytick={0,10,20,30,40},
  yticklabel={\pgfmathprintnumber{\tick}\%},
  ylabel={Forgetting Rate},
  ylabel style={font=\scriptsize},
  xtick={1,2,3,4,5},
  xticklabels={
    {FreqGen (full)},
    {w/o Distillation},
    {w/o Feature VAE},
    {w/o Replay buffer},
    {w/o buffer \& VAE}
  },
  xticklabel style={font=\tiny, rotate=40, anchor=east},
  legend style={at={(0.5,-0.40)}, anchor=north, legend columns=2,
                font=\tiny, draw=none, fill=none},
  major x tick style={draw=none},
  ymajorgrids, grid style={dashed, gray!20}
]
  \addplot[fill=ieegreen, draw=ieegreen!60!black,
    error bars/.cd, y dir=both, y explicit,
    error bar style={black, line width=0.4pt}] coordinates {
    (1,7.18) +- (0,2.41) (2,9.46) +- (0,2.27) (3,9.03) +- (0,1.47)
    (4,30.54) +- (0,1.19) (5,38.47) +- (0,1.50)
  }; \addlegendentry{BCI-IV 2a}

  \addplot[fill=barblue, draw=barblue!60!black,
    error bars/.cd, y dir=both, y explicit,
    error bar style={black, line width=0.4pt}] coordinates {
    (1,6.52) +- (0,1.74) (2,7.60) +- (0,0.61) (3,9.32) +- (0,1.77)
    (4,16.61) +- (0,1.04) (5,27.26) +- (0,1.03)
  }; \addlegendentry{High-Gamma}
\end{axis}
\end{tikzpicture}
\par\vspace{2pt}\footnotesize\textbf{(c)} Final Forgetting (FF) $\downarrow$\par
\end{minipage}

\vspace{15pt}
\caption{Component ablation of FreqGen on both datasets. Each variant removes
one or more mechanisms from the full model, and the two without the replay
buffer also run without distillation; error bars span one standard deviation over
five seeds. Removing the bounded replay buffer of real features produces by far the
largest degradation on both datasets, while the Feature VAE and the distillation
term each contribute a smaller gain, whose interval in average accuracy overlaps
that of the full model.}
\label{fig:ablation_bars_grouped}
\end{figure*}
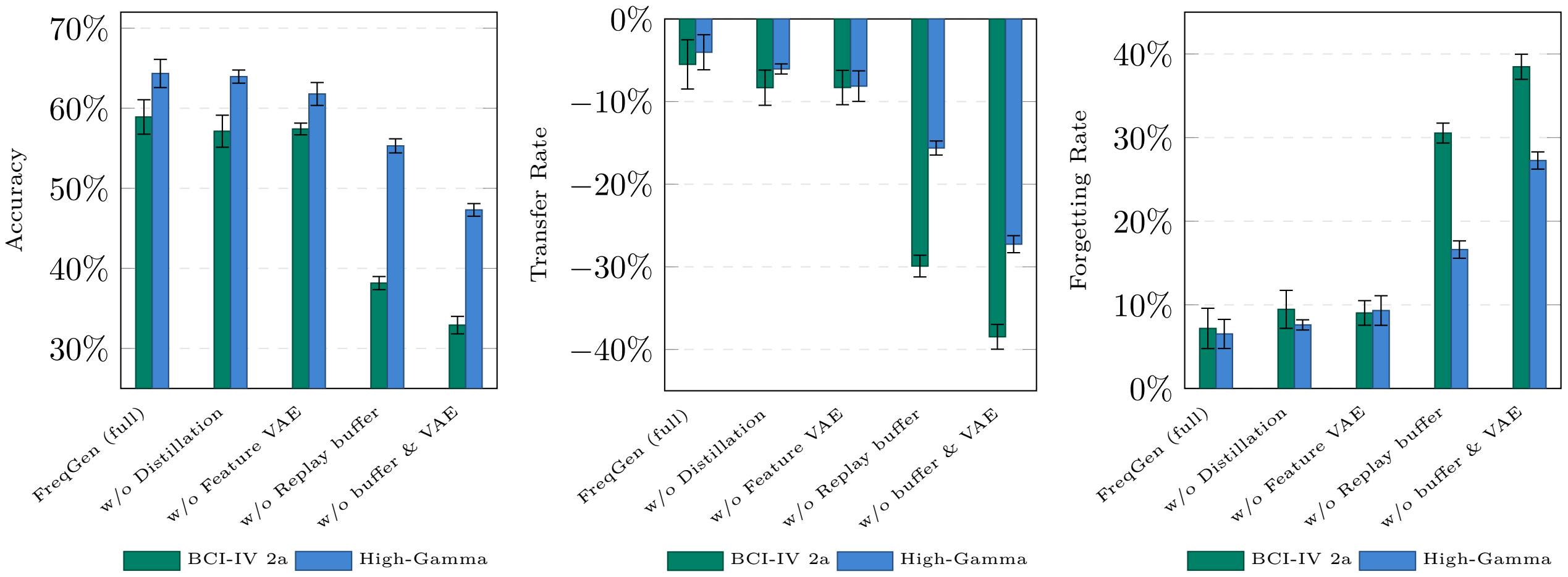

\textbf{Averaged performance.} 
Fig.~\ref{fig:ablation_bars_grouped} visualizes the per-component
contributions across all three metrics. The asymmetry is stark:
removing the replay buffer produces by far the largest degradation,
with final forgetting rising from $7.18\%$ to $30.54\%$ on BCI-IV~2a
and from $6.52\%$ to $16.61\%$ on High-Gamma, and average accuracy falling by 20.8 and 9.0 percentage points. This configuration retains no frozen teacher and therefore drops self-distillation along with the buffer, so these figures bound the buffer's contribution from above rather than isolating it; the isolated cost of distillation is the 1.78 and 0.39 points given by the \emph{w/o Knowledge Distillation} row. Removing the feature VAE
costs $1.50$ points of average accuracy on BCI-IV~2a and $2.56$ on
High-Gamma, and removing the distillation term costs $1.78$ and $0.39$;
both intervals overlap that of the full model, so each contributes a
smaller gain than the buffer and neither is individually decisive.
The two smaller components swap places between datasets: distillation contributes more on BCI-IV 2a and the Feature VAE more on High-Gamma. Every removal lowers average accuracy on both.

\textbf{Subject-level analysis.}
The asymmetry is confirmed at the subject level
(Fig.~\ref{fig:heatmap_combined}): the two rows without the replay buffer
are visually distinct from the others on both heatmaps. In the
\emph{w/o Replay buffer} row, subjects S1--S7 of BCI-IV~2a all fall below
$0.35$, at or near the four-class chance level, while S8 and S9, the last
two seen, stay above $0.70$; on High-Gamma S4, S8 and S9 fall below
$0.40$. Removing the generator as well also loses S8 of BCI-IV~2a, which
drops to $0.37$. The variants that keep the buffer, including the full
model, stay above $0.38$ on every subject.
The heatmaps also separate difficulty from forgetting: S2, S5 and S6 on
BCI-IV~2a and S9 on High-Gamma are weak under every variant that keeps the
buffer, including the full model, so these subjects are intrinsically
harder to decode rather than disproportionately forgotten.

\pgfplotsset{colormap={bluesmap}{
  rgb255=(247,251,255) rgb255=(222,235,247) rgb255=(198,219,239)
  rgb255=(158,202,225) rgb255=(107,174,214) rgb255=(66,146,198)
  rgb255=(33,113,181)  rgb255=(8,81,156)    rgb255=(8,48,107)}}
\begin{figure*}[t]
\centering
\begin{minipage}[b]{0.40\textwidth}\centering
\begin{tikzpicture}
\begin{axis}[
  width=4.6cm, height=3.0cm, scale only axis,
  enlargelimits=false, axis on top, colormap name=bluesmap,
  point meta min=0.20, point meta max=1.00, 
  xtick={0,1,2,3,4,5,6,7,8}, xticklabels={{S1},{S2},{S3},{S4},{S5},{S6},{S7},{S8},{S9}}, xticklabel style={font=\tiny},
  ytick={0,1,2,3,4}, yticklabels={{FreqGen (full)},{w/o Distillation},{w/o Feature VAE},{w/o Replay buffer},{w/o buffer \& VAE}}, yticklabel style={font=\tiny},
  y dir=reverse, tick style={draw=none},
  nodes near coords={\pgfmathprintnumber[fixed,precision=2]{\pgfplotspointmeta}},
  every node near coord/.append style={font=\tiny, anchor=center},
]
\addplot[matrix plot*, mesh/cols=9, mesh/ordering=rowwise,
         point meta=explicit] table[row sep=\\, meta index=2] {
x y C \\ 0 0 0.70 \\ 1 0 0.41 \\ 2 0 0.67 \\ 3 0 0.52 \\ 4 0 0.46 \\ 5 0 0.43 \\ 6 0 0.64 \\ 7 0 0.76 \\ 8 0 0.71 \\ 0 1 0.67 \\ 1 1 0.41 \\ 2 1 0.68 \\ 3 1 0.49 \\ 4 1 0.41 \\ 5 1 0.43 \\ 6 1 0.58 \\ 7 1 0.75 \\ 8 1 0.73 \\ 0 2 0.67 \\ 1 2 0.47 \\ 2 2 0.69 \\ 3 2 0.46 \\ 4 2 0.39 \\ 5 2 0.42 \\ 6 2 0.61 \\ 7 2 0.73 \\ 8 2 0.73 \\ 0 3 0.31 \\ 1 3 0.24 \\ 2 3 0.27 \\ 3 3 0.25 \\ 4 3 0.25 \\ 5 3 0.33 \\ 6 3 0.32 \\ 7 3 0.75 \\ 8 3 0.72 \\ 0 4 0.27 \\ 1 4 0.25 \\ 2 4 0.25 \\ 3 4 0.25 \\ 4 4 0.25 \\ 5 4 0.32 \\ 6 4 0.26 \\ 7 4 0.37 \\ 8 4 0.74 \\};
\end{axis}
\end{tikzpicture}
\par\vspace{3pt}\footnotesize\textbf{(a)} BCI-IV 2a\par
\end{minipage}\hfill
\begin{minipage}[b]{0.57\textwidth}\centering
\begin{tikzpicture}
\begin{axis}[
  width=7.0cm, height=3.0cm, scale only axis,
  enlargelimits=false, axis on top, colormap name=bluesmap,
  point meta min=0.20, point meta max=1.00, colorbar right, colorbar style={width=2.4mm, ylabel={Accuracy},ylabel style={font=\scriptsize}, yticklabel style={font=\tiny},ytick={0.2,0.4,0.6,0.8,1.0}},
  xtick={0,1,2,3,4,5,6,7,8,9,10,11,12,13}, xticklabels={{S1},{S2},{S3},{S4},{S5},{S6},{S7},{S8},{S9},{S10},{S11},{S12},{S13},{S14}}, xticklabel style={font=\tiny},
  ytick={0,1,2,3,4}, yticklabels={{FreqGen (full)},{w/o Distillation},{w/o Feature VAE},{w/o Replay buffer},{w/o buffer \& VAE}}, yticklabel style={font=\tiny},
  y dir=reverse, tick style={draw=none},
  nodes near coords={\pgfmathprintnumber[fixed,precision=2]{\pgfplotspointmeta}},
  every node near coord/.append style={font=\tiny, anchor=center},
]
\addplot[matrix plot*, mesh/cols=14, mesh/ordering=rowwise,
         point meta=explicit] table[row sep=\\, meta index=2] {
x y C \\ 0 0 0.56 \\ 1 0 0.58 \\ 2 0 0.67 \\ 3 0 0.67 \\ 4 0 0.67 \\ 5 0 0.61 \\ 6 0 0.66 \\ 7 0 0.68 \\ 8 0 0.45 \\ 9 0 0.65 \\ 10 0 0.52 \\ 11 0 0.75 \\ 12 0 0.71 \\ 13 0 0.84 \\ 0 1 0.55 \\ 1 1 0.59 \\ 2 1 0.66 \\ 3 1 0.68 \\ 4 1 0.63 \\ 5 1 0.60 \\ 6 1 0.67 \\ 7 1 0.66 \\ 8 1 0.44 \\ 9 1 0.65 \\ 10 1 0.55 \\ 11 1 0.73 \\ 12 1 0.70 \\ 13 1 0.85 \\ 0 2 0.54 \\ 1 2 0.58 \\ 2 2 0.66 \\ 3 2 0.66 \\ 4 2 0.64 \\ 5 2 0.60 \\ 6 2 0.64 \\ 7 2 0.68 \\ 8 2 0.39 \\ 9 2 0.60 \\ 10 2 0.49 \\ 11 2 0.69 \\ 12 2 0.63 \\ 13 2 0.85 \\ 0 3 0.52 \\ 1 3 0.57 \\ 2 3 0.63 \\ 3 3 0.38 \\ 4 3 0.65 \\ 5 3 0.53 \\ 6 3 0.60 \\ 7 3 0.38 \\ 8 3 0.39 \\ 9 3 0.55 \\ 10 3 0.48 \\ 11 3 0.53 \\ 12 3 0.69 \\ 13 3 0.85 \\ 0 4 0.47 \\ 1 4 0.59 \\ 2 4 0.66 \\ 3 4 0.26 \\ 4 4 0.60 \\ 5 4 0.50 \\ 6 4 0.63 \\ 7 4 0.29 \\ 8 4 0.31 \\ 9 4 0.30 \\ 10 4 0.34 \\ 11 4 0.50 \\ 12 4 0.28 \\ 13 4 0.88 \\};
\end{axis}
\end{tikzpicture}
\par\vspace{3pt}\footnotesize\textbf{(b)} High-Gamma\par
\end{minipage}

\vspace{4pt}
\caption{Per-subject final accuracy for FreqGen and each ablation variant,
averaged over five seeds. Removing the replay buffer collapses accuracy on
S1--S7 of BCI-IV~2a, and lowers it by 22 to 30 points on S4, S8 and S12 of
High-Gamma, while leaving the last-seen subjects intact, the signature of
catastrophic forgetting rather than of a harder decoding problem. Subjects
S2, S5 and S6 on BCI-IV~2a and S9 on High-Gamma remain weak for every
variant that keeps the buffer, including the full model, indicating intrinsic difficulty rather than
disproportionate forgetting.}
\label{fig:heatmap_combined}
\end{figure*}
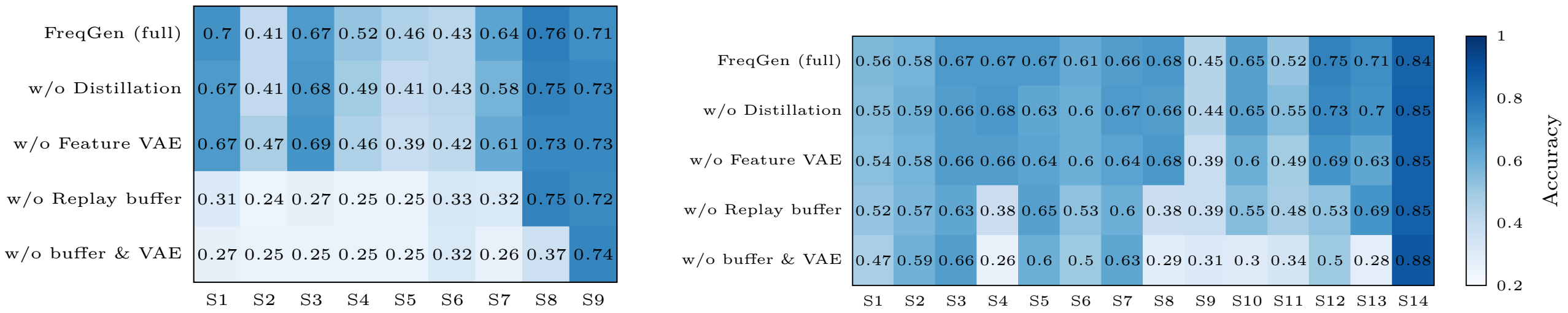

\textbf{Forgetting dynamics.} Fig.~\ref{fig:seq_decoding_combined}
contrasts training-time accuracy $a_{i,i}$ with final accuracy
$a_{N,i}$ for the full model against the two most consequential
ablations, removal of the feature VAE and removal of the replay buffer,
on a per-subject basis. For the full model the gap between $a_{i,i}$
and $a_{N,i}$ averages $4.9$ percentage points on BCI-IV~2a and $3.7$
on High-Gamma, against $7.4$ and $7.6$ once the feature VAE is removed,
so the generator narrows the training-to-final gap on both datasets.
Removing the replay buffer is far more damaging: on BCI-IV~2a every
subject except the last two ends between $24$ and $33\%$, at or near
the four-class chance level, while their training-time accuracies stay
within about $5$ points of the full model's. The collapse is therefore in retention rather than in acquisition: an unprotected generator does not prevent catastrophic interference on its own. Protected by self-replay, the same generator reduces final forgetting from 30.54\% to 14.16\% on BCI-IV 2a and from 16.61\% to 11.62\% on High-Gamma (Table~\ref{tab:ablation}).

\definecolor{greendark}{HTML}{1A7A5E}
\definecolor{greenlight}{HTML}{2BBD8E}
\definecolor{reddark}{HTML}{B01C1C}
\definecolor{reddashed}{HTML}{C0392B}
\definecolor{pinkdark}{HTML}{C0748A}
\definecolor{pinklight}{HTML}{D4A0B0}
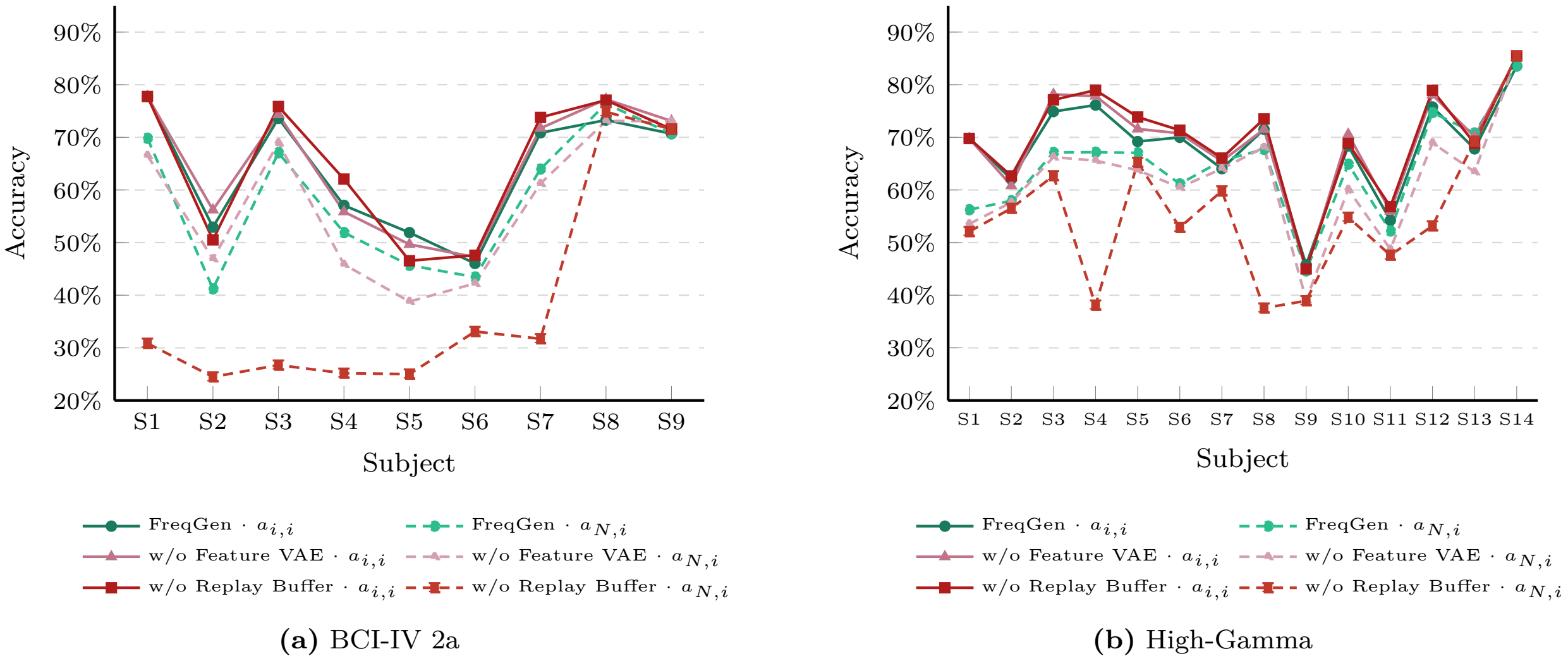
\begin{figure*}[t]
\centering
\begin{minipage}{0.48\textwidth}
\centering
\begin{tikzpicture}
\begin{axis}[
    width=0.95\linewidth, height=0.70\linewidth,
    ymin=20, ymax=95, xmin=0.5, xmax=9.5,
    xtick={1,2,3,4,5,6,7,8,9}, xticklabels={S1,S2,S3,S4,S5,S6,S7,S8,S9}, xticklabel style={font=\scriptsize},
    ytick={20,30,40,50,60,70,80,90},
    yticklabel={\pgfmathprintnumber{\tick}\%}, yticklabel style={font=\scriptsize},
    xlabel={Subject}, xlabel style={font=\footnotesize},
    ylabel={Accuracy}, ylabel style={font=\footnotesize},
    ymajorgrids=true, grid style={dashed, gray!30},
    axis x line*=bottom, axis y line*=left,
    legend columns=2,
    legend style={at={(0.5,-0.26)}, anchor=north, draw=none, fill=none,
                  font=\tiny, cells={anchor=west}},
    mark size=1.3pt, thick
]
\addplot[color=greendark, solid, mark=*] coordinates {(1,77.76) (2,52.93) (3,73.62) (4,57.07) (5,51.90) (6,46.03) (7,70.86) (8,73.28) (9,70.69)};
\addlegendentry{FreqGen $\cdot$ $a_{i,i}$}
\addplot[color=greenlight, densely dashed, mark=*] coordinates {(1,69.83) (2,41.21) (3,67.07) (4,51.90) (5,45.69) (6,43.45) (7,63.97) (8,76.38) (9,70.69)};
\addlegendentry{FreqGen $\cdot$ $a_{N,i}$}
\addplot[color=pinkdark, solid, mark=triangle*] coordinates {(1,77.76) (2,56.21) (3,74.31) (4,55.86) (5,49.66) (6,47.24) (7,71.72) (8,77.24) (9,73.10)};
\addlegendentry{w/o Feature VAE $\cdot$ $a_{i,i}$}
\addplot[color=pinklight, densely dashed, mark=triangle*] coordinates {(1,66.55) (2,46.90) (3,68.97) (4,45.86) (5,38.79) (6,42.24) (7,61.21) (8,73.10) (9,73.10)};
\addlegendentry{w/o Feature VAE $\cdot$ $a_{N,i}$}
\addplot[color=reddark, solid, mark=square*] coordinates {(1,77.76) (2,50.52) (3,75.86) (4,62.07) (5,46.55) (6,47.59) (7,73.79) (8,77.07) (9,71.55)};
\addlegendentry{w/o Replay Buffer $\cdot$ $a_{i,i}$}
\addplot[color=reddashed, densely dashed, mark=square*] coordinates {(1,30.86) (2,24.48) (3,26.72) (4,25.17) (5,25.00) (6,33.10) (7,31.72) (8,74.83) (9,71.55)};
\addlegendentry{w/o Replay Buffer $\cdot$ $a_{N,i}$}
\end{axis}
\end{tikzpicture}
\par\vspace{2pt}\footnotesize\textbf{(a)} BCI-IV~2a\par
\end{minipage}%
\hfill
\begin{minipage}{0.48\textwidth}
\centering
\begin{tikzpicture}
\begin{axis}[
    width=0.95\linewidth, height=0.70\linewidth,
    ymin=20, ymax=95, xmin=0.5, xmax=14.5,
    xtick={1,2,3,4,5,6,7,8,9,10,11,12,13,14}, xticklabels={S1,S2,S3,S4,S5,S6,S7,S8,S9,S10,S11,S12,S13,S14}, xticklabel style={font=\tiny},
    ytick={20,30,40,50,60,70,80,90},
    yticklabel={\pgfmathprintnumber{\tick}\%}, yticklabel style={font=\scriptsize},
    xlabel={Subject}, xlabel style={font=\footnotesize},
    ylabel={Accuracy}, ylabel style={font=\footnotesize},
    ymajorgrids=true, grid style={dashed, gray!30},
    axis x line*=bottom, axis y line*=left,
    legend columns=2,
    legend style={at={(0.5,-0.26)}, anchor=north, draw=none, fill=none,
                  font=\tiny, cells={anchor=west}},
    mark size=1.3pt, thick
]
\addplot[color=greendark, solid, mark=*] coordinates {(1,69.79) (2,62.05) (3,74.90) (4,76.13) (5,69.20) (6,70.00) (7,64.04) (8,71.53) (9,45.77) (10,68.37) (11,54.23) (12,75.77) (13,67.81) (14,83.56)};
\addlegendentry{FreqGen $\cdot$ $a_{i,i}$}
\addplot[color=greenlight, densely dashed, mark=*] coordinates {(1,56.25) (2,57.95) (3,67.12) (4,67.17) (5,67.05) (6,61.15) (7,65.58) (8,67.73) (9,44.62) (10,64.90) (11,52.21) (12,74.71) (13,70.83) (14,83.56)};
\addlegendentry{FreqGen $\cdot$ $a_{N,i}$}
\addplot[color=pinkdark, solid, mark=triangle*] coordinates {(1,69.79) (2,60.82) (3,78.17) (4,77.83) (5,71.59) (6,70.77) (7,65.48) (8,71.53) (9,44.71) (10,70.58) (11,55.96) (12,78.08) (13,70.10) (14,85.19)};
\addlegendentry{w/o Feature VAE $\cdot$ $a_{i,i}$}
\addplot[color=pinklight, densely dashed, mark=triangle*] coordinates {(1,53.54) (2,57.64) (3,66.25) (4,65.57) (5,63.75) (6,60.48) (7,64.04) (8,68.10) (9,39.13) (10,60.10) (11,48.75) (12,68.94) (13,63.44) (14,85.19)};
\addlegendentry{w/o Feature VAE $\cdot$ $a_{N,i}$}
\addplot[color=reddark, solid, mark=square*] coordinates {(1,69.79) (2,62.67) (3,77.12) (4,78.96) (5,73.86) (6,71.35) (7,66.06) (8,73.50) (9,45.00) (10,68.85) (11,56.83) (12,78.94) (13,68.85) (14,85.48)};
\addlegendentry{w/o Replay Buffer $\cdot$ $a_{i,i}$}
\addplot[color=reddashed, densely dashed, mark=square*] coordinates {(1,52.08) (2,56.51) (3,62.69) (4,38.11) (5,65.23) (6,52.88) (7,59.81) (8,37.55) (9,38.94) (10,54.81) (11,47.60) (12,53.17) (13,69.27) (14,85.48)};
\addlegendentry{w/o Replay Buffer $\cdot$ $a_{N,i}$}
\end{axis}
\end{tikzpicture}
\par\vspace{2pt}\footnotesize\textbf{(b)} High-Gamma\par
\end{minipage}
\vspace{10pt}
\caption{Sequential decoding performance on (a) BCI-IV~2a and (b)
High-Gamma, averaged over five seeds. Each panel plots per-subject accuracy
at training time $a_{i,i}$ (solid) against final accuracy $a_{N,i}$ after the
whole sequence (dashed), for FreqGen and two ablations. The gap between the
two lines is that subject's forgetting. FreqGen has the smallest average gap
on both datasets, $4.9$ points on BCI-IV~2a and $3.7$ on High-Gamma, against
$7.4$ and $7.6$ without the feature VAE. Removing the replay buffer is far
more damaging: on BCI-IV~2a every subject but the last two falls to between
$24$ and $33\%$, at or near the four-class chance level, so replay from an \emph{unprotected} generator does not preserve earlier subjects. The exemplar-free configuration of Table~2, whose generator is protected by self-replay, is not shown here.}
\label{fig:seq_decoding_combined}
\end{figure*}

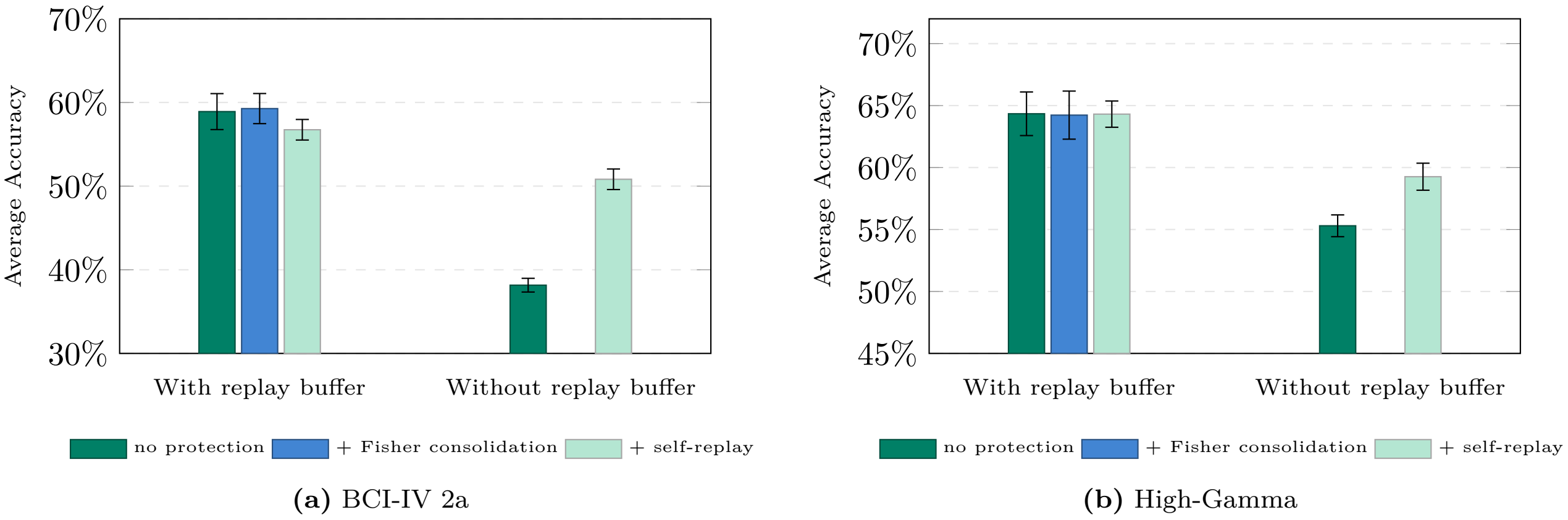
\begin{figure*}[t]
\centering

\begin{minipage}[t]{0.49\textwidth}
\centering
\begin{tikzpicture}
\begin{axis}[
  width=0.95\linewidth, height=0.62\linewidth,
  ybar=2pt, bar width=11pt,
  area legend,
  ymin=30, ymax=70,
  ytick={30,40,50,60,70},
  yticklabel={\pgfmathprintnumber{\tick}\%},
  ylabel={Average Accuracy},
  ylabel style={font=\scriptsize},
  xtick={1,2},
  xticklabels={{With replay buffer}, {Without replay buffer}},
  xticklabel style={font=\scriptsize},
  legend style={at={(0.5,-0.22)}, anchor=north, legend columns=3,
                font=\tiny, draw=none, fill=none},
  major x tick style={draw=none},
  ymajorgrids, grid style={dashed, gray!20},
  enlarge x limits=0.45
]
  \addplot[fill=ieegreen, draw=ieegreen!60!black,
    error bars/.cd, y dir=both, y explicit,
    error bar style={black, line width=0.4pt}] coordinates {
    (1,58.91) +- (0,2.15) (2,38.16) +- (0,0.82)
  }; \addlegendentry{no protection}

  \addplot[fill=barblue, draw=barblue!60!black,
    error bars/.cd, y dir=both, y explicit,
    error bar style={black, line width=0.4pt}] coordinates {
    (1,59.27) +- (0,1.80)
  }; \addlegendentry{+ Fisher consolidation}

  \addplot[fill=greenfill, draw=gray!70,
    error bars/.cd, y dir=both, y explicit,
    error bar style={black, line width=0.4pt}] coordinates {
    (1,56.74) +- (0,1.23) (2,50.82) +- (0,1.23)
  }; \addlegendentry{+ self-replay}
\end{axis}
\end{tikzpicture}
\par\vspace{2pt}\footnotesize\textbf{(a)} BCI-IV 2a\par
\end{minipage}\hfill
\begin{minipage}[t]{0.49\textwidth}
\centering
\begin{tikzpicture}
\begin{axis}[
  width=0.95\linewidth, height=0.62\linewidth,
  ybar=2pt, bar width=11pt,
  area legend,
  ymin=45, ymax=72,
  ytick={45,50,55,60,65,70},
  yticklabel={\pgfmathprintnumber{\tick}\%},
  ylabel={Average Accuracy},
  ylabel style={font=\scriptsize},
  xtick={1,2},
  xticklabels={{With replay buffer}, {Without replay buffer}},
  xticklabel style={font=\scriptsize},
  legend style={at={(0.5,-0.22)}, anchor=north, legend columns=3,
                font=\tiny, draw=none, fill=none},
  major x tick style={draw=none},
  ymajorgrids, grid style={dashed, gray!20},
  enlarge x limits=0.45
]
  \addplot[fill=ieegreen, draw=ieegreen!60!black,
    error bars/.cd, y dir=both, y explicit,
    error bar style={black, line width=0.4pt}] coordinates {
    (1,64.34) +- (0,1.76) (2,55.30) +- (0,0.88)
  }; \addlegendentry{no protection}

  \addplot[fill=barblue, draw=barblue!60!black,
    error bars/.cd, y dir=both, y explicit,
    error bar style={black, line width=0.4pt}] coordinates {
    (1,64.23) +- (0,1.94)
  }; \addlegendentry{+ Fisher consolidation}

  \addplot[fill=greenfill, draw=gray!70,
    error bars/.cd, y dir=both, y explicit,
    error bar style={black, line width=0.4pt}] coordinates {
    (1,64.31) +- (0,1.06) (2,59.26) +- (0,1.09)
  }; \addlegendentry{+ self-replay}
\end{axis}
\end{tikzpicture}
\par\vspace{2pt}\footnotesize\textbf{(b)} High-Gamma\par
\end{minipage}

\vspace{6pt}
\caption{Effect of protecting the generator, with and without the bounded
replay buffer of real features. Error bars span one standard deviation over five
seeds. When the replay buffer is present, neither Fisher-weighted consolidation nor
self-replay improves average accuracy beyond seed variation, and consolidation
raises the persistent state from $4.399$ to $8.279$~MB on BCI-IV~2a and from
$15.233$ to $28.187$~MB on High-Gamma. When the replay buffer is removed and the
generator carries all replay, self-replay recovers $12.66$ points on BCI-IV~2a
and $3.96$ on High-Gamma. Generator forgetting therefore binds only when real features are unavailable to anchor the replay distribution. The configurations FreqGen actually uses are the unprotected one when the replay buffer is present, and the self-replay one when it is not; Fisher consolidation is reported here because it was evaluated, not because the final design contains it.}
\label{fig:generator_forgetting}
\end{figure*}

\paragraph{Generator Protection} A standing concern in sequential
generative replay is that the generator itself forgets as new subjects
arrive. Figure~\ref{fig:generator_forgetting} tests directly whether
that failure mode binds here, comparing the unprotected generator with generator self-replay, with and without the bounded replay buffer of real features, and with Fisher-weighted consolidation when the buffer is present.

With the buffer present, neither mechanism helps. Average accuracy
moves from $58.91\%$ unprotected to $59.27\%$ with consolidation and
$56.74\%$ with self-replay on BCI-IV~2a, and from $64.34\%$ to
$64.23\%$ and $64.31\%$ on High-Gamma, none of them an improvement beyond
seed-to-seed variation, while consolidation raises the
persistent state from $4.399$ to $8.279$~MB and from $15.233$ to
$28.187$~MB. Without the buffer the picture changes: self-replay
recovers $12.66$ percentage points of average accuracy on BCI-IV~2a and
$3.96$ on High-Gamma.

Generator forgetting therefore binds only when real features are
unavailable to anchor the replay distribution. FreqGen accordingly
leaves the generator unprotected in its default configuration and
enables self-replay only in the exemplar-free one.

\paragraph{Effect of Subject Ordering.}
A practical continual learning system must be robust to the order in which subjects arrive, as clinical deployments cannot control enrollment sequences.
We evaluate FreqGen under five subject orderings (the canonical S1$\to$S9 / S1$\to$S14 order, its reverse and three random permutations) and report AA, BWT, and FF for each.

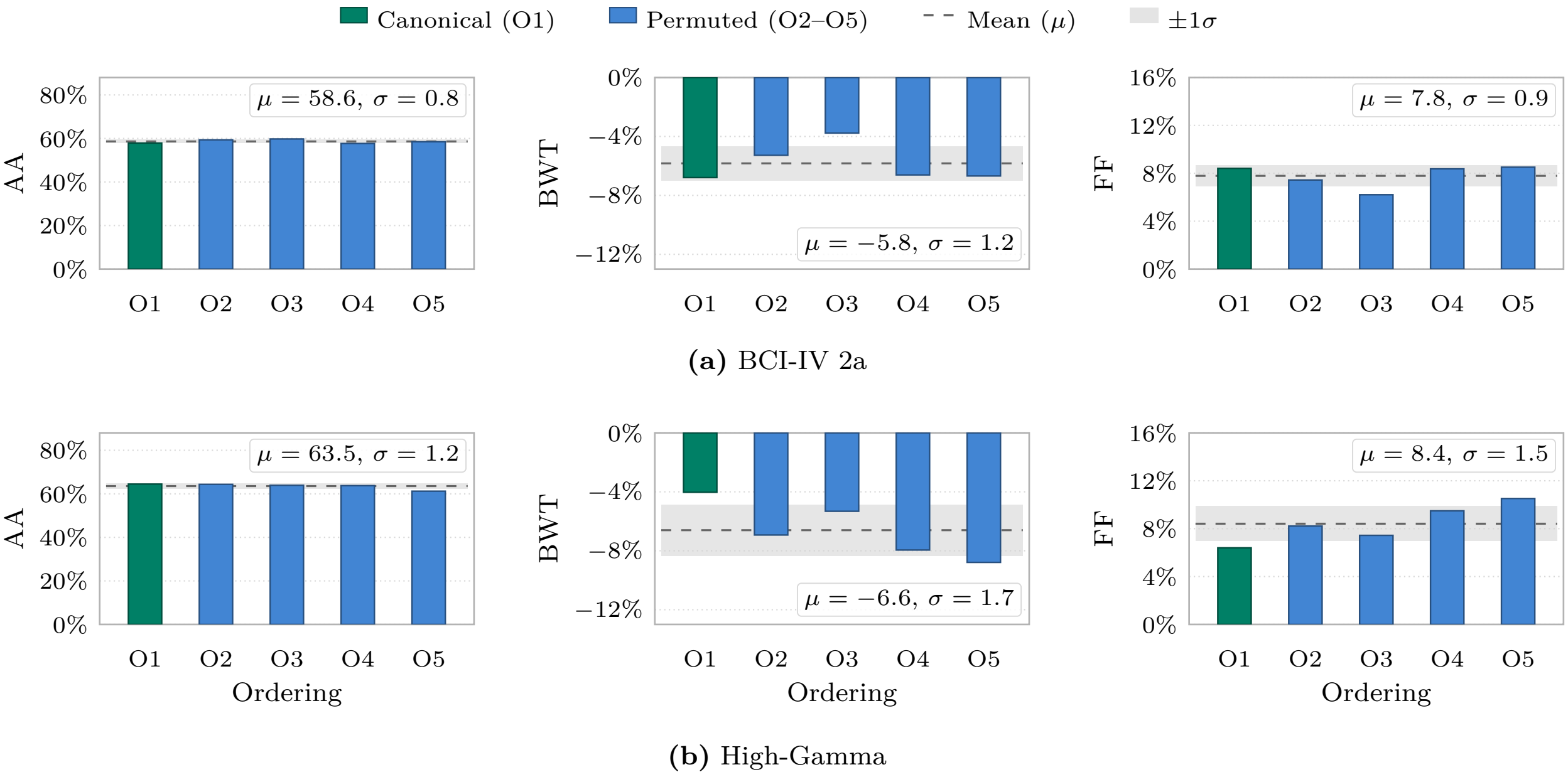
\begin{figure*}[t]
\centering
\pgfplotsset{
  orderplot/.style={
    width=\linewidth,
    height=3.6cm,
    ybar,
    bar width=10pt,
    bar shift=0pt,
    axis line style={gray!60, line width=0.5pt},
    xtick={1,2,3,4,5},
    xticklabels={O1,O2,O3,O4,O5},
    xticklabel style={font=\scriptsize},
    yticklabel style={font=\scriptsize},
    yticklabel={\pgfmathprintnumber{\tick}\%},
    xlabel style={font=\footnotesize, yshift=2pt},
    ylabel style={font=\footnotesize, yshift=-2pt},
    enlarge x limits=0.16,
    tick style={draw=none},
    ymajorgrids,
    grid style={densely dotted, gray!30},
  },
    /tikz/statbox/.style={
    font=\scriptsize,
    inner sep=2pt,
    fill=white,
    fill opacity=0.85,
    text opacity=1,
    draw=gray!30,
    line width=0.35pt,
    rounded corners=1.2pt,
  }
}
\begingroup\scriptsize
\tikz[baseline=-0.5ex]\draw[fill=ieegreen,draw=ieegreen!60!black,line width=0.4pt] (0,0) rectangle (0.28,0.16);~Canonical (O1)\qquad
\tikz[baseline=-0.5ex]\draw[fill=barblue,draw=barblue!60!black,line width=0.4pt] (0,0) rectangle (0.28,0.16);~Permuted (O2--O5)\qquad
\tikz[baseline=-0.5ex]\draw[gray!80!black,dashed,line width=0.7pt] (0,0.08) -- (0.35,0.08);~Mean ($\mu$)\qquad
\tikz[baseline=-0.5ex]\fill[sigmaband,fill opacity=0.6] (0,0) rectangle (0.3,0.16);~$\pm 1\sigma$
\endgroup
\par\vspace{6pt}

\begin{minipage}[b]{0.325\textwidth}\centering
\begin{tikzpicture}
\begin{axis}[
  orderplot,
  ymin=0, ymax=88, ytick={0,20,40,60,80},
  ylabel={AA},
]
\draw[fill=sigmaband,draw=none,fill opacity=0.55]
  (axis cs:0.45,57.830) rectangle (axis cs:5.55,59.450);
\draw[gray!80!black,dashed,line width=0.6pt]
  (axis cs:0.45,58.640) -- (axis cs:5.55,58.640);
\addplot[fill=ieegreen,draw=ieegreen!60!black,line width=0.45pt]
  coordinates {(1,57.89)};
\addplot[fill=barblue,draw=barblue!60!black,line width=0.45pt]
  coordinates {(2,59.36) (3,59.77) (4,57.69) (5,58.49)};
\node[statbox,anchor=north east] at (rel axis cs:0.98,0.97)
  {$\mu=58.6$, $\sigma=0.8$};
\end{axis}
\end{tikzpicture}
\end{minipage}\hfill
\begin{minipage}[b]{0.325\textwidth}\centering
\begin{tikzpicture}
\begin{axis}[
  orderplot,
  ymin=-13, ymax=0, ytick={-12,-8,-4,0},
  ylabel={BWT},
]
\draw[fill=sigmaband,draw=none,fill opacity=0.55]
  (axis cs:0.45,-6.992) rectangle (axis cs:5.55,-4.660);
\draw[gray!80!black,dashed,line width=0.6pt]
  (axis cs:0.45,-5.826) -- (axis cs:5.55,-5.826);
\draw[gray!60,line width=0.5pt]
  (axis cs:0.4,0) -- (axis cs:5.6,0);
\addplot[fill=ieegreen,draw=ieegreen!60!black,line width=0.45pt]
  coordinates {(1,-6.79)};
\addplot[fill=barblue,draw=barblue!60!black,line width=0.45pt]
  coordinates {(2,-5.28) (3,-3.77) (4,-6.61) (5,-6.68)};
\node[statbox,anchor=south east] at (rel axis cs:0.98,0.04)
  {$\mu=-5.8$, $\sigma=1.2$};
\end{axis}
\end{tikzpicture}
\end{minipage}\hfill
\begin{minipage}[b]{0.325\textwidth}\centering
\begin{tikzpicture}
\begin{axis}[
  orderplot,
  ymin=0, ymax=16, ytick={0,4,8,12,16},
  ylabel={FF},
]
\draw[fill=sigmaband,draw=none,fill opacity=0.55]
  (axis cs:0.45,6.910) rectangle (axis cs:5.55,8.666);
\draw[gray!80!black,dashed,line width=0.6pt]
  (axis cs:0.45,7.788) -- (axis cs:5.55,7.788);
\addplot[fill=ieegreen,draw=ieegreen!60!black,line width=0.45pt]
  coordinates {(1,8.41)};
\addplot[fill=barblue,draw=barblue!60!black,line width=0.45pt]
  coordinates {(2,7.44) (3,6.21) (4,8.37) (5,8.51)};
\node[statbox,anchor=north east] at (rel axis cs:0.98,0.97)
  {$\mu=7.8$, $\sigma=0.9$};
\end{axis}
\end{tikzpicture}
\end{minipage}
\par\vspace{2pt}{\footnotesize\textbf{(a)} BCI-IV 2a}\par
\vspace{10pt}

\begin{minipage}[b]{0.325\textwidth}\centering
\begin{tikzpicture}
\begin{axis}[
  orderplot,
  ymin=0, ymax=88, ytick={0,20,40,60,80},
  xlabel={Ordering}, ylabel={AA},
]
\draw[fill=sigmaband,draw=none,fill opacity=0.55]
  (axis cs:0.45,62.348) rectangle (axis cs:5.55,64.740);
\draw[gray!80!black,dashed,line width=0.6pt]
  (axis cs:0.45,63.544) -- (axis cs:5.55,63.544);
\addplot[fill=ieegreen,draw=ieegreen!60!black,line width=0.45pt]
  coordinates {(1,64.48)};
\addplot[fill=barblue,draw=barblue!60!black,line width=0.45pt]
  coordinates {(2,64.34) (3,63.93) (4,63.76) (5,61.21)};
\node[statbox,anchor=north east] at (rel axis cs:0.98,0.97)
  {$\mu=63.5$, $\sigma=1.2$};
\end{axis}
\end{tikzpicture}
\end{minipage}\hfill
\begin{minipage}[b]{0.325\textwidth}\centering
\begin{tikzpicture}
\begin{axis}[
  orderplot,
  ymin=-13, ymax=0, ytick={-12,-8,-4,0},
  xlabel={Ordering}, ylabel={BWT},
]
\draw[fill=sigmaband,draw=none,fill opacity=0.55]
  (axis cs:0.45,-8.334) rectangle (axis cs:5.55,-4.874);
\draw[gray!80!black,dashed,line width=0.6pt]
  (axis cs:0.45,-6.604) -- (axis cs:5.55,-6.604);
\draw[gray!60,line width=0.5pt]
  (axis cs:0.4,0) -- (axis cs:5.6,0);
\addplot[fill=ieegreen,draw=ieegreen!60!black,line width=0.45pt]
  coordinates {(1,-4.03)};
\addplot[fill=barblue,draw=barblue!60!black,line width=0.45pt]
  coordinates {(2,-6.93) (3,-5.32) (4,-7.95) (5,-8.79)};
\node[statbox,anchor=south east] at (rel axis cs:0.98,0.04)
  {$\mu=-6.6$, $\sigma=1.7$};
\end{axis}
\end{tikzpicture}
\end{minipage}\hfill
\begin{minipage}[b]{0.325\textwidth}\centering
\begin{tikzpicture}
\begin{axis}[
  orderplot,
  ymin=0, ymax=16, ytick={0,4,8,12,16},
  xlabel={Ordering}, ylabel={FF},
]
\draw[fill=sigmaband,draw=none,fill opacity=0.55]
  (axis cs:0.45,6.956) rectangle (axis cs:5.55,9.872);
\draw[gray!80!black,dashed,line width=0.6pt]
  (axis cs:0.45,8.414) -- (axis cs:5.55,8.414);
\addplot[fill=ieegreen,draw=ieegreen!60!black,line width=0.45pt]
  coordinates {(1,6.4)};
\addplot[fill=barblue,draw=barblue!60!black,line width=0.45pt]
  coordinates {(2,8.22) (3,7.44) (4,9.49) (5,10.52)};
\node[statbox,anchor=north east] at (rel axis cs:0.98,0.97)
  {$\mu=8.4$, $\sigma=1.5$};
\end{axis}
\end{tikzpicture}
\end{minipage}
\par\vspace{2pt}{\footnotesize\textbf{(b)} High-Gamma}\par
\vspace{4pt}

\caption{FreqGen under five subject orderings on BCI-IV~2a (top) and
High-Gamma (bottom), three seeds each. O1 is the canonical order, O2
reverses it, and O3--O5 are random permutations. The green bar marks the
canonical order, the dashed line the mean across orderings and the grey band
$\pm1\sigma$. Average accuracy varies by $2.08$ percentage points on
BCI-IV~2a and $3.27$ on High-Gamma between the best and the worst ordering.}
\label{fig:order_sensitivity_metrics}
\end{figure*}

Figure~\ref{fig:order_sensitivity_metrics} summarises AA, BWT and FF
across the five orderings for both datasets. On BCI-IV~2a average
accuracy ranges from $57.69\%$ to $59.77\%$, a spread of $2.08$
percentage points ($\mu = 58.64$, $\sigma = 0.81$), and final forgetting
from $6.21$ to $8.51$ points ($\mu = 7.79$, $\sigma = 0.88$). On
High-Gamma the spread is wider but remains modest: average accuracy
from $61.21\%$ to $64.48\%$, $3.27$ points ($\mu = 63.54$,
$\sigma = 1.20$), and final forgetting from $6.40$ to $10.52$ points
($\mu = 8.41$, $\sigma = 1.46$). The canonical order is the second-worst of the five on BCI-IV 2a for average accuracy, but on High-Gamma it is the best on all three metrics, so the High-Gamma results of Table~\ref{tab:main_results} sit at the favourable end of the range. Averaged over the five orderings FreqGen reaches 63.54\% average accuracy and 8.41 points of final forgetting.

Across orderings the standard deviation of average accuracy is $0.81$ and
$1.20$ points, below the seed-to-seed standard deviation of a single
ordering ($\pm2.15$ on BCI-IV~2a and $\pm1.76$ on High-Gamma,
Table~\ref{tab:main_results}), so these experiments cannot separate the
effect of subject order on average accuracy from that of the random seed.
Figure~\ref{fig:order_sensitivity_subjects} resolves this by subject:
S5 and S6 on BCI-IV~2a and S9 and S11 on High-Gamma remain among the
weakest under every ordering, and S2 under four of the five, which points to intrinsic difficulty
rather than ordering-induced forgetting. The position analysis in the
same figure shows no consistent advantage to arriving later: on
High-Gamma the first four positions average $70.5\%$ training-time
accuracy against $71.3\%$ for the last four, and on BCI-IV~2a the first
position is the strongest of all.

\begin{figure*}[t]
\centering
\begin{tikzpicture}
\begin{axis}[ieee, width=0.47\textwidth, height=0.22\textwidth,
  ymin=30, ymax=90, ytick={40,60,80}, yticklabel={\pgfmathprintnumber{\tick}\%},
  ylabel={Final Accuracy}, xlabel={Subject},
  xtick={1,2,3,4,5,6,7,8,9}, xticklabels={S1,S2,S3,S4,S5,S6,S7,S8,S9}, xmin=0.5, xmax=9.5,
  xticklabel style={font=\scriptsize},
  legend pos=south east, legend style={font=\scriptsize},
]
\addplot[greyline,thin,no marks,forget plot] coordinates{(1,68.10) (2,37.64) (3,66.38) (4,50.29) (5,46.26) (6,41.38) (7,62.93) (8,76.44) (9,71.55)};
\addplot[greyline,thin,no marks,forget plot] coordinates{(1,68.39) (2,55.17) (3,73.85) (4,51.44) (5,43.97) (6,44.54) (7,61.21) (8,69.83) (9,65.80)};
\addplot[greyline,thin,no marks,forget plot] coordinates{(1,65.52) (2,42.53) (3,73.85) (4,55.17) (5,43.10) (6,44.54) (7,69.25) (8,70.98) (9,72.99)};
\addplot[greyline,thin,no marks,forget plot] coordinates{(1,70.11) (2,47.99) (3,68.39) (4,50.00) (5,41.09) (6,49.71) (7,55.75) (8,68.97) (9,67.24)};
\addplot[greyline,thin,no marks,forget plot] coordinates{(1,65.80) (2,46.26) (3,66.38) (4,58.33) (5,38.22) (6,47.99) (7,58.91) (8,69.25) (9,75.29)};
\addplot[name path=U,draw=none,forget plot] coordinates{(1,69.30) (2,51.75) (3,73.18) (4,56.27) (5,45.25) (6,48.55) (7,66.12) (8,73.85) (9,74.12)};
\addplot[name path=L,draw=none,forget plot] coordinates{(1,65.87) (2,40.09) (3,66.36) (4,49.82) (5,39.81) (6,42.71) (7,57.10) (8,68.33) (9,67.03)};
\addplot[greenfill,opacity=0.55,forget plot] fill between[of=U and L];
\addplot[ieegreen,thick,mark=*,mark size=1.6pt,
  mark options={fill=ieegreen,draw=ieegreen}] coordinates{(1,67.58) (2,45.92) (3,69.77) (4,53.05) (5,42.53) (6,45.63) (7,61.61) (8,71.09) (9,70.57)};
\addlegendentry{Mean $\pm$ 1\,s.d.}
\end{axis}
\end{tikzpicture}\hfill
\begin{tikzpicture}
\begin{axis}[ieee, width=0.47\textwidth, height=0.22\textwidth,
  ymin=30, ymax=90, ytick={40,60,80}, yticklabel={\pgfmathprintnumber{\tick}\%},
  ylabel={Final Accuracy}, xlabel={Subject},
  xtick={1,2,3,4,5,6,7,8,9,10,11,12,13,14}, xticklabels={S1,S2,S3,S4,S5,S6,S7,S8,S9,S10,S11,S12,S13,S14}, xmin=0.5, xmax=14.5,
  xticklabel style={font=\scriptsize,rotate=30,anchor=north east},
  legend pos=south east, legend style={font=\scriptsize},
]
\addplot[greyline,thin,no marks,forget plot] coordinates{(1,57.29) (2,58.80) (3,65.87) (4,67.45) (5,67.61) (6,60.26) (7,65.71) (8,66.46) (9,45.51) (10,66.99) (11,52.08) (12,74.84) (13,71.01) (14,82.85)};
\addplot[greyline,thin,no marks,forget plot] coordinates{(1,65.62) (2,66.15) (3,75.00) (4,73.43) (5,67.61) (6,67.79) (7,62.02) (8,68.92) (9,38.46) (10,60.42) (11,51.92) (12,72.44) (13,54.51) (14,76.44)};
\addplot[greyline,thin,no marks,forget plot] coordinates{(1,60.07) (2,61.20) (3,72.44) (4,82.55) (5,63.64) (6,63.62) (7,66.83) (8,63.60) (9,40.87) (10,62.98) (11,44.87) (12,71.96) (13,62.85) (14,77.56)};
\addplot[greyline,thin,no marks,forget plot] coordinates{(1,54.51) (2,67.86) (3,76.60) (4,74.37) (5,71.78) (6,67.95) (7,57.37) (8,61.35) (9,45.83) (10,66.99) (11,46.79) (12,65.87) (13,55.73) (14,79.65)};
\addplot[greyline,thin,no marks,forget plot] coordinates{(1,56.60) (2,55.90) (3,64.42) (4,81.45) (5,62.50) (6,62.34) (7,59.62) (8,68.30) (9,47.60) (10,52.88) (11,46.47) (12,70.67) (13,54.69) (14,73.56)};
\addplot[name path=U,draw=none,forget plot] coordinates{(1,62.66) (2,66.45) (3,75.74) (4,81.42) (5,69.93) (6,67.43) (7,65.88) (8,68.59) (9,47.07) (10,67.28) (11,51.42) (12,74.12) (13,66.17) (14,81.13)};
\addplot[name path=L,draw=none,forget plot] coordinates{(1,54.98) (2,57.52) (3,65.99) (4,70.28) (5,63.33) (6,61.36) (7,58.74) (8,62.86) (9,40.23) (10,56.83) (11,45.44) (12,68.19) (13,53.35) (14,74.89)};
\addplot[greenfill,opacity=0.55,forget plot] fill between[of=U and L];
\addplot[ieegreen,thick,mark=*,mark size=1.6pt,
  mark options={fill=ieegreen,draw=ieegreen}] coordinates{(1,58.82) (2,61.98) (3,70.87) (4,75.85) (5,66.63) (6,64.39) (7,62.31) (8,65.73) (9,43.65) (10,62.05) (11,48.43) (12,71.16) (13,59.76) (14,78.01)};
\addlegendentry{Mean $\pm$ 1\,s.d.}
\end{axis}
\end{tikzpicture}
\par\vspace{4pt}
\makebox[0.47\textwidth]{\small\textbf{(a) BCI-IV~2a final accuracy}}\hfill
\makebox[0.47\textwidth]{\small\textbf{(b) High-Gamma final accuracy}}
\vspace{12pt}

\begin{tikzpicture}
\begin{axis}[ieee, width=0.47\textwidth, height=0.22\textwidth,
  ybar, bar width=9pt, enlarge x limits=0.06,
  ymin=0, ymax=100, ytick={0,20,40,60,80}, yticklabel={\pgfmathprintnumber{\tick}\%},
  ylabel={Acc.\ at Training Time}, xlabel={Position in Sequence},
  xtick=data, xticklabels={P1,P2,P3,P4,P5,P6,P7,P8,P9}, xticklabel style={font=\scriptsize},
]
\addplot[fill=barblue,draw=barblue!80!black,
  error bars/.cd, y dir=both, y explicit,
  error bar style={black,line width=0.5pt},
  error mark options={rotate=90,mark size=1.6pt,line width=0.5pt},
] coordinates{(1,78.79)+-(0,3.59) (2,68.68)+-(0,7.99) (3,69.42)+-(0,9.79) (4,52.53)+-(0,3.00) (5,60.34)+-(0,11.18) (6,53.68)+-(0,8.08) (7,63.56)+-(0,13.79) (8,63.68)+-(0,8.03) (9,63.68)+-(0,10.37)};
\end{axis}
\end{tikzpicture}\hfill
\begin{tikzpicture}
\begin{axis}[ieee, width=0.47\textwidth, height=0.22\textwidth,
  ybar, bar width=6pt, enlarge x limits=0.06,
  ymin=0, ymax=100, ytick={0,20,40,60,80}, yticklabel={\pgfmathprintnumber{\tick}\%},
  ylabel={Acc.\ at Training Time}, xlabel={Position in Sequence},
  xtick=data, xticklabels={P1,P2,P3,P4,P5,P6,P7,P8,P9,P10,P11,P12,P13,P14}, xticklabel style={font=\scriptsize,rotate=30,anchor=north east},
]
\addplot[fill=barblue,draw=barblue!80!black,
  error bars/.cd, y dir=both, y explicit,
  error bar style={black,line width=0.5pt},
  error mark options={rotate=90,mark size=1.6pt,line width=0.5pt},
] coordinates{(1,73.69)+-(0,14.05) (2,65.11)+-(0,6.57) (3,74.07)+-(0,5.93) (4,69.01)+-(0,9.76) (5,73.99)+-(0,5.49) (6,65.64)+-(0,7.49) (7,65.83)+-(0,7.66) (8,66.89)+-(0,12.69) (9,64.37)+-(0,10.70) (10,71.86)+-(0,6.56) (11,72.63)+-(0,11.08) (12,75.69)+-(0,4.43) (13,67.36)+-(0,11.65) (14,69.30)+-(0,13.01)};
\end{axis}
\end{tikzpicture}
\par\vspace{4pt}
\makebox[0.47\textwidth]{\small\textbf{(c) BCI-IV~2a training-time accuracy}}\hfill
\makebox[0.47\textwidth]{\small\textbf{(d) High-Gamma training-time accuracy}}
\vspace{8pt}
\caption{Subject-level ordering sensitivity of FreqGen, over five orderings
and three seeds each. \textbf{Top}: final accuracy per subject; grey lines are
individual orderings, the green line their mean and the band $\pm1$\,s.d.
across orderings. The same subjects stay hard across orderings: S5 and S6
on BCI-IV~2a and S9 and S11 on High-Gamma are among the lowest under every
ordering, and S2 under four of the five, which
points to intrinsic difficulty rather than ordering-induced forgetting.
\textbf{Bottom}: accuracy at training time by position in the sequence,
averaged over orderings and subjects, with error bars spanning $\pm1$\,s.d.
across orderings. Position confers no consistent advantage: on High-Gamma the
first four positions average $70.5\%$ against $71.3\%$ for the last four, and
on BCI-IV~2a the first position is the strongest, so arriving later in the
sequence does not by itself yield higher training-time accuracy.}
\label{fig:order_sensitivity_subjects}
\end{figure*}

\paragraph{Per-Class Forgetting.}
Figure~\ref{fig:per_class_detailed_analysis} decomposes forgetting at the level of individual classes. Forgetting is concentrated in
particular classes rather than spread evenly, but not the same class on both datasets: on BCI-IV 2a tongue loses most at 12.0 percentage points of backward transfer, with feet at 9.2, while on High-Gamma feet loses most at 14.5. This is consistent with the known difficulty of feet and tongue imagery in EEG, whose neural
correlates are spectrally less distinct in the alpha--beta
range~\cite{pfurtscheller1999eeg}. \emph{Left hand} is essentially
unaffected on both datasets ($+0.6$ and $-0.8$), and on High-Gamma the
\emph{rest} class improves over the sequence ($+2.6$). The seed spread
is wide for the most-affected classes, so these are indicative rather
than sharply separated.

The per-class final accuracy panels further show that class-level
performance is subject-dependent rather than uniform: S2 on BCI-IV~2a
retains $55.2\%$ on right hand but only $17.2\%$ on tongue, so its low
overall score reflects one class collapsing rather than uniform decay.
This motivates class-aware replay strategies as future work.

\begin{figure*}[t]
\centering
\begin{tikzpicture}
\begin{axis}[
  width=0.44\textwidth, height=0.25\textwidth,
  xlabel={Subject}, ylabel={Final Accuracy},
  xlabel style={font=\footnotesize}, ylabel style={font=\footnotesize},
  xmin=0.5, xmax=9.5, ymin=0, ymax=112,
  ytick={0,20,40,60,80,100}, yticklabel={\pgfmathprintnumber{\tick}\%},
  xtick={1,2,3,4,5,6,7,8,9}, xticklabels={S1,S2,S3,S4,S5,S6,S7,S8,S9}, xticklabel style={font=\scriptsize},
  yticklabel style={font=\scriptsize},
  ymajorgrids=true, grid style={dashed,gray!30},
  legend style={at={(0.5,1.03)}, anchor=south, legend columns=4,
                font=\scriptsize, draw=none, fill=none, column sep=3pt},
]
\addplot+[thick, color=barblue, mark=square*, mark size=1.4pt, mark options={solid,fill=barblue}] coordinates {(1,80.00) (2,44.14) (3,79.31) (4,60.00) (5,60.00) (6,50.34) (7,72.41) (8,91.72) (9,79.31)};
\addlegendentry{Left Hand}
\addplot+[thick, color=ieegreen, mark=triangle*, mark size=1.4pt, mark options={solid,fill=ieegreen}] coordinates {(1,78.62) (2,55.17) (3,77.24) (4,64.83) (5,48.28) (6,44.14) (7,60.00) (8,73.79) (9,57.93)};
\addlegendentry{Right Hand}
\addplot+[thick, color=red!70!black, mark=diamond*, mark size=1.4pt, mark options={solid,fill=red!70!black}] coordinates {(1,60.00) (2,48.28) (3,51.72) (4,31.72) (5,35.17) (6,40.69) (7,60.69) (8,51.03) (9,66.21)};
\addlegendentry{Feet}
\addplot+[thick, color=gray!70!black, mark=pentagon*, mark size=1.4pt, mark options={solid,fill=gray!70!black}] coordinates {(1,60.69) (2,17.24) (3,60.00) (4,51.03) (5,39.31) (6,38.62) (7,62.76) (8,88.97) (9,79.31)};
\addlegendentry{Tongue}
\end{axis}
\end{tikzpicture}\hfill
\begin{tikzpicture}
\begin{axis}[
  width=0.44\textwidth, height=0.25\textwidth,
  ybar, bar width=14pt, bar shift=0pt,
  xmin=0.5, xmax=4.5, ymin=-28, ymax=10,
  ytick={-25,-20,-15,-10,-5,0,5}, yticklabel={\pgfmathprintnumber{\tick}\%},
  ylabel={Per-Class BWT}, ylabel style={font=\footnotesize},
  yticklabel style={font=\scriptsize},
  ymajorgrids=true, grid style={dashed,gray!30},
  xtick={1,2,3,4}, xticklabels={Left Hand, Right Hand, Feet, Tongue},
  xticklabel style={font=\scriptsize, rotate=15, anchor=north east},
]
\draw[gray,line width=0.4pt] (axis cs:0.5,0) -- (axis cs:4.5,0);
\addplot[fill=barblue, draw=barblue!70!black, error bars/.cd, y dir=both, y explicit, error bar style={black,line width=0.5pt}, error mark options={rotate=90,mark size=2pt,line width=0.5pt}] coordinates {(1,0.60)+-(0,4.62)};
\addplot[fill=ieegreen, draw=ieegreen!70!black, error bars/.cd, y dir=both, y explicit, error bar style={black,line width=0.5pt}, error mark options={rotate=90,mark size=2pt,line width=0.5pt}] coordinates {(2,-1.38)+-(0,5.85)};
\addplot[fill=red!70!black, draw=red!70!black!70!black, error bars/.cd, y dir=both, y explicit, error bar style={black,line width=0.5pt}, error mark options={rotate=90,mark size=2pt,line width=0.5pt}] coordinates {(3,-9.22)+-(0,10.98)};
\addplot[fill=gray!70!black, draw=gray!70!black!70!black, error bars/.cd, y dir=both, y explicit, error bar style={black,line width=0.5pt}, error mark options={rotate=90,mark size=2pt,line width=0.5pt}] coordinates {(4,-11.98)+-(0,7.53)};
\end{axis}
\end{tikzpicture}
\par\vspace{3pt}
\makebox[0.44\textwidth]{\small\textbf{(a) BCI-IV~2a --- Per-Class Final Accuracy}}\hfill
\makebox[0.44\textwidth]{\small\textbf{(b) BCI-IV~2a --- Per-Class Backward Transfer}}
\vspace{14pt}

\begin{tikzpicture}
\begin{axis}[
  width=0.44\textwidth, height=0.25\textwidth,
  xlabel={Subject}, ylabel={Final Accuracy},
  xlabel style={font=\footnotesize}, ylabel style={font=\footnotesize},
  xmin=0.5, xmax=14.5, ymin=0, ymax=112,
  ytick={0,20,40,60,80,100}, yticklabel={\pgfmathprintnumber{\tick}\%},
  xtick={1,2,3,4,5,6,7,8,9,10,11,12,13,14}, xticklabels={S1,S2,S3,S4,S5,S6,S7,S8,S9,S10,S11,S12,S13,S14}, xticklabel style={font=\tiny},
  yticklabel style={font=\scriptsize},
  ymajorgrids=true, grid style={dashed,gray!30},
  legend style={at={(0.5,1.03)}, anchor=south, legend columns=4,
                font=\scriptsize, draw=none, fill=none, column sep=3pt},
]
\addplot+[thick, color=barblue, mark=square*, mark size=1.4pt, mark options={solid,fill=barblue}] coordinates {(1,48.33) (2,66.25) (3,80.38) (4,74.72) (5,50.91) (6,63.85) (7,71.92) (8,49.76) (9,50.38) (10,65.00) (11,52.69) (12,84.23) (13,72.50) (14,86.92)};
\addlegendentry{Left Hand}
\addplot+[thick, color=ieegreen, mark=triangle*, mark size=1.4pt, mark options={solid,fill=ieegreen}] coordinates {(1,39.17) (2,71.84) (3,65.77) (4,69.06) (5,69.09) (6,57.31) (7,45.77) (8,68.78) (9,41.15) (10,66.15) (11,40.77) (12,80.77) (13,61.67) (14,89.23)};
\addlegendentry{Right Hand}
\addplot+[thick, color=red!70!black, mark=diamond*, mark size=1.4pt, mark options={solid,fill=red!70!black}] coordinates {(1,60.83) (2,67.76) (3,38.08) (4,45.28) (5,80.91) (6,54.62) (7,51.54) (8,56.59) (9,36.54) (10,53.08) (11,41.15) (12,59.23) (13,72.50) (14,76.92)};
\addlegendentry{Feet}
\addplot+[thick, color=gray!70!black, mark=pentagon*, mark size=1.4pt, mark options={solid,fill=gray!70!black}] coordinates {(1,76.67) (2,26.12) (3,84.23) (4,79.62) (5,67.27) (6,68.85) (7,93.08) (8,96.50) (9,50.38) (10,75.38) (11,74.23) (12,74.62) (13,76.67) (14,81.15)};
\addlegendentry{Rest}
\end{axis}
\end{tikzpicture}\hfill
\begin{tikzpicture}
\begin{axis}[
  width=0.44\textwidth, height=0.25\textwidth,
  ybar, bar width=14pt, bar shift=0pt,
  xmin=0.5, xmax=4.5, ymin=-28, ymax=10,
  ytick={-25,-20,-15,-10,-5,0,5}, yticklabel={\pgfmathprintnumber{\tick}\%},
  ylabel={Per-Class BWT}, ylabel style={font=\footnotesize},
  yticklabel style={font=\scriptsize},
  ymajorgrids=true, grid style={dashed,gray!30},
  xtick={1,2,3,4}, xticklabels={Left Hand, Right Hand, Feet, Rest},
  xticklabel style={font=\scriptsize, rotate=15, anchor=north east},
]
\draw[gray,line width=0.4pt] (axis cs:0.5,0) -- (axis cs:4.5,0);
\addplot[fill=barblue, draw=barblue!70!black, error bars/.cd, y dir=both, y explicit, error bar style={black,line width=0.5pt}, error mark options={rotate=90,mark size=2pt,line width=0.5pt}] coordinates {(1,-0.78)+-(0,3.61)};
\addplot[fill=ieegreen, draw=ieegreen!70!black, error bars/.cd, y dir=both, y explicit, error bar style={black,line width=0.5pt}, error mark options={rotate=90,mark size=2pt,line width=0.5pt}] coordinates {(2,-3.43)+-(0,3.23)};
\addplot[fill=red!70!black, draw=red!70!black!70!black, error bars/.cd, y dir=both, y explicit, error bar style={black,line width=0.5pt}, error mark options={rotate=90,mark size=2pt,line width=0.5pt}] coordinates {(3,-14.46)+-(0,9.17)};
\addplot[fill=gray!70!black, draw=gray!70!black!70!black, error bars/.cd, y dir=both, y explicit, error bar style={black,line width=0.5pt}, error mark options={rotate=90,mark size=2pt,line width=0.5pt}] coordinates {(4,2.60)+-(0,2.60)};
\end{axis}
\end{tikzpicture}
\par\vspace{3pt}
\makebox[0.44\textwidth]{\small\textbf{(c) High-Gamma --- Per-Class Final Accuracy}}\hfill
\makebox[0.44\textwidth]{\small\textbf{(d) High-Gamma --- Per-Class Backward Transfer}}
\vspace{4pt}
\caption{Per-class forgetting analysis on BCI-IV~2a (top) and High-Gamma
(bottom), averaged over five seeds. Panels (a) and (c) give the final accuracy
of the completed model class by class and subject. Panels (b) and (d) give
backward transfer per class, with error bars spanning one standard deviation
over seeds. Forgetting is concentrated in particular classes rather than
spread evenly: tongue ($-$12.0 points) and feet ($-$9.2) lose most on BCI-IV 2a and feet ($-$14.5) on High-Gamma,
 while left hand is
essentially unaffected on both ($+0.6$ and $-0.8$) and rest even improves on
High-Gamma ($+2.6$). The seed spread is wide for the most-affected classes,
so these are indicative rather than sharply separated.}
\label{fig:per_class_detailed_analysis}
\end{figure*}

\paragraph{Buffer Composition.}
The buffer is filled by uniform reservoir sampling and is never
partitioned or rebalanced by class, by frequency band or by subject. It
nevertheless remains close to balanced across classes: at the end of the
sequence the $200$ stored items divide as $26.2$, $23.3$, $24.9$ and
$25.6$ percent across the four classes on BCI-IV~2a, and $24.7$, $25.2$,
$24.6$ and $25.5$ percent on High-Gamma, averaged over the five seeds.
The largest departure from an even quarter is under three percentage
points. Because every subject in both datasets contributes trials from
all four classes in roughly equal numbers, uniform sampling over the
stream is sufficient here, and no class-balancing mechanism is required.

\section{Discussion}
\label{sec:discussion}

\subsection{Role of the Band-Covariance Representation}
Our representation is not a conventional frequency summary. Whereas channel-wise spectral features retain only the diagonal of each band's covariance matrix, the tangent-space construction described in Section~\ref{sec:component1} also retains the off-diagonal co-variation between channel pairs. For motor imagery, this structure is informative, because the discriminative signal lies not only in power at individual sites but also in which sensorimotor sites desynchronise together.

Two properties follow from the construction and matter for continual learning. First, descriptor dimension depends on channel count, not trial length: $759$ values replace $22\times1001$ samples on BCI-IV~2a, and $2{,}970$ replace $44\times1000$ on High-Gamma. A generative model over $759$ dimensions can be fitted from the 414 training trials provided by one BCI-IV 2a subject; a model of raw trials would have to cover $22\times1001$ values from the same data. Second, at matched item counts, feature replay requires roughly thirty times fewer bytes on BCI-IV~2a and fifteen times fewer on High-Gamma.

The construction requires no fitting. The tangent-space projection is taken at the identity rather than at an estimated mean, and the normalisation in Equation~(\ref{eq:trialz}) uses only the current trial. As a result, no statistic crosses trials, subjects or sequence stages. Every method in Table~\ref{tab:main_results} can therefore share the representation without access to information unavailable at that point in the stream, isolating the continual learning mechanism rather than the input.
Overall, we claim that this representation is compact enough to support online generative replay with the few trials available per subject in EEG, and fixed enough to be shared by all methods.

\subsection{Effect of Generator Protection on Forgetting}
\label{sec:protection}
Generative replay methods commonly treat generator forgetting as a
failure mode that must be prevented explicitly. The results of
Table~\ref{tab:ablation} show that in this setting the question is
conditional: protection matters only when the generator is the sole
source of replay.

With the bounded replay buffer in place, neither mechanism we evaluated
improves the outcome. Fisher-weighted consolidation moves average
accuracy from $58.91\%$ to $59.27\%$ on BCI-IV~2a and from $64.34\%$ to
$64.23\%$ on High-Gamma, and final forgetting from $7.18$ to $6.92$ and
from $6.52$ to $6.96$ points. Generator self-replay moves average
accuracy to $56.74\%$ and $64.31\%$, essentially unchanged on High-Gamma but
$2.17$ points lower on BCI-IV~2a. The differences due to consolidation are
smaller than the seed-to-seed standard deviation of the arms being
compared, so none of them is a difference we can claim. Consolidation
is not free, however: it carries a Fisher diagonal and a parameter copy
for the generator, raising the persistent state from $4.399$ to
$8.279$~MB on BCI-IV~2a and from $15.233$ to $28.187$~MB on
High-Gamma, close to a doubling in both cases.

Remove the buffer and the picture changes completely. With the
generator carrying all replay, self-replay raises average accuracy from
$38.16\%$ to $50.82\%$ on BCI-IV~2a and from $55.30\%$ to $59.26\%$ on
High-Gamma, gains of $12.66$ and $3.96$ percentage points that sit well
outside seed variation.

The reading we take from this is that generator forgetting binds only
when no real features are available to anchor the replay distribution.
A small set of stored real vectors appears to do the same work that
explicit parameter protection would, at lower cost, which is consistent
with the t-SNE result of Section~\ref{sec:experiments}: the generator
does not reproduce the real feature distribution closely, so its samples
are most useful alongside real ones rather than in place of them.
FreqGen therefore leaves the generator unprotected by default and
enables self-replay only in the exemplar-free configuration of
Table~\ref{tab:exemplar_free}. We note that this conclusion is drawn
from sequences of nine and fourteen subjects; whether protection begins
to pay for itself over substantially longer streams is not something
these experiments can settle.

\subsection{Limitations and Open Challenges}

Several questions fall outside what this study could establish, and we
set them out here as directions rather than as results.

\paragraph{Scale of the evidence.}
Our conclusions rest on two datasets, nine and fourteen subjects, four
motor classes and five seeds per method. These data are enough to
rank FreqGen first on both benchmarks and all three metrics at an equal
number of stored items, but not enough to resolve differences on the order of one to
two percentage points, which corresponds to the gap between FreqGen
and the strongest replay baselines. Deciding whether this gap reflects
a stable effect would require more seeds, more datasets and
longer subject streams than were available here. We have been careful
throughout to report the ranking rather than to claim a separation we
cannot support.

\paragraph{Fidelity of the generator.}
The feature VAE captures class-discriminative structure but does not
reproduce the real feature distribution: a $1$-nearest-neighbour
two-sample test separates generated from real features for over $91\%$
of points on both datasets, and even with self-replay the exemplar-free configuration stays 8.1 and 5.1 points below the full model (Table~\ref{tab:ablation}). A stronger density model over the same compact feature space, a normalising flow
or a diffusion model rather than a VAE, is the most direct route to
improving it. We have not attempted that comparison here.

\paragraph{Subject identity.}
FreqGen does not store raw EEG, but the descriptors it stores are not
anonymous. A logistic-regression probe trained on the 3{,}726 training
descriptors of BCI-IV~2a identifies the subject of all 414 held-out
validation descriptors ($100\%$, against $11.1\%$ by chance and $12.6\%$
with permuted labels). On High-Gamma, with 9{,}698 training and 1{,}088
held-out descriptors, the probe also reaches $100\%$, against $7.1\%$ by
chance. A membership-inference probe, which scores each real trial by its
distance to the nearest of 1{,}024 generated features, reaches an AUC of
$0.501$, against $0.502$ for a class-conditional Gaussian control, so we
find no evidence that the generator reproduces individual training trials.
Both probes concern known subjects under a random trial split and give no
privacy guarantee. We therefore make no privacy claim: what FreqGen avoids
is the retention of raw recordings.

\paragraph{Forward transfer.}
Entries above the diagonal of the accuracy matrix average 30.5\% on BCI-IV 2a, close to the four-class chance level, and 40.4\% on High-Gamma, where the gain is confined to a few subjects (Figure~\ref{fig:acc_matrix}), so little of what is learned from earlier subjects transfers to a subject the model has not yet seen, and what does is not something the present design controls. For a deployed system this is the difference between
shortening calibration for returning users and shortening it for new
ones, and only the former is addressed by the present design. Combining
feature replay with a cross-subject alignment step is a natural next
step we have not taken.

\paragraph{Subject ordering.}
We had anticipated path-dependency as a further limitation, on the
reasoning that an atypical subject arriving early would anchor the
generator badly. The ordering experiments of Section~\ref{sec:experiments}
give a mixed answer: average accuracy varies by only $2.08$ and $3.27$
percentage points across five orderings, but on High-Gamma final forgetting
ranges from $6.40$ to $10.52$ points and the canonical order is the most
favourable of the five. How this develops
over substantially longer streams, where a poor early fit has more
subsequent stages to propagate through, remains open.
\section{Conclusion}
\label{sec:conclusion}

We introduced FreqGen, a continual learning framework for motor imagery EEG decoding that performs replay in a compact band-covariance feature space. A class-conditional variational autoencoder trained on data from the current subject generates feature descriptors for previously encountered subjects. When exemplar retention is permitted, a bounded buffer of real descriptors anchors the replay distribution. A frozen copy of the classifier from the preceding stage provides distillation targets for the same replay batch.

FreqGen's largest gains were observed in the exemplar-free setting. Without retaining examples from previous subjects, FreqGen achieved mean accuracies of $50.82\%$ on BCI-IV~2a and $59.26\%$ on High-Gamma, compared with at most $33.39\%$ and $48.40\%$, respectively, for our re-implementations of EWC, LwF and ProNECL. When exemplar retention was permitted, FreqGen achieved accuracies of $58.91\%$ and $64.34\%$ on the two datasets, with reductions in final forgetting of $20.5\%$ and $21.4\%$, respectively. However, the observed differences were within the variation across random seeds for the configurations compared.

Three findings limit the scope of these results. In the presence of a replay buffer, protecting the generator did not improve performance on either dataset, whereas consolidation approximately doubled the size of the persistent state. When methods were matched by persistent-state size rather than by the number of stored items, both ER and DER++ outperformed FreqGen. A method with an unbounded buffer also outperformed FreqGen by $4.10$ percentage points on BCI-IV~2a and $6.61$ percentage points on High-Gamma. These results support a specific conclusion: when examples from previous subjects cannot be retained, replay from a generator trained in a fixed feature space can recover a substantial fraction of the accuracy gains afforded by a replay buffer.

\section*{Generative AI Statement}

The authors affirm that the core research concept, research questions, and methodological formulations were developed by the human authors. The initial manuscript draft was also written by the authors. The code repository was developed by the author with assistance from ChatGPT, and Claude was used to debug and extend the experiment code to the author’s
specifications. The authors also used Claude to polish the language and readability of
the manuscript. All experimental design and evaluation, output analysis, and verification of the manuscript and code repository were performed by the authors. After using related generative AI tools, the authors reviewed and
edited the content as needed and take full responsibility for the
content of the publication.

\bibliographystyle{unsrtnat}
\bibliography{references}

\end{document}